\documentclass[12pt]{article}
\usepackage{fullpage}
\usepackage[authoryear]{natbib}
\usepackage[utf8]{inputenc}
\usepackage{amsmath}
\usepackage{amssymb}
\usepackage{amsfonts,}
\usepackage{bbm}
\usepackage{graphicx}
\usepackage{float}
\usepackage{caption}
\usepackage{subcaption,mathrsfs,multirow}
\usepackage[ruled]{algorithm2e}
\usepackage{array}
\usepackage{enumitem}

\usepackage{xr}
\usepackage{amsthm}

\theoremstyle{definition}
\newtheorem{theorem}{Theorem}
\usepackage{verbatim}
\usepackage{listings}
\usepackage{color}

\newcommand{\var}{\ensuremath{\operatorname{Var}}}

\newcommand{\cov}{\ensuremath{\operatorname{Cov}}}

\usepackage{epsfig}
\usepackage{wasysym}

\usepackage{color}

\newcommand{\comout}[1]{}

\def\subopt{_{\mbox{\tiny opt}}}
\def\gopt{g\subopt}

\def\Psc{\mathcal{P}}

\def\lpbox#1{\vskip1mm \begin{center}
        \hspace{.0\textwidth}\vbox{\hrule\hbox{\vrule\kern6pt
\parbox{.95\textwidth}{\kern6pt \blue #1 (LP)\vskip6pt}\kern6pt\vrule}\hrule}
        \end{center} \vskip-5mm}

\usepackage[usenames,dvipsnames,svgnames,table]{xcolor}
\usepackage[colorlinks=true,
            linkcolor=red,
            urlcolor=blue,
            citecolor=blue]{hyperref}

\graphicspath{{./}{./Figures/}}

\usepackage{setspace}

\definecolor{lbcolor}{rgb}{0.95,0.95,0.95}
\def\EE{\mathbb{E}}
\def\PP{\mathbb{P}}
\def\RR{\mathbb{R}}

\def\Lscr{\mathscr{L}}

\def\PTE{\mbox{PTE}}
\def\PTEhat{\widehat{\mbox{PTE}}}

\def\ghat{\widehat{g}}

\def\muhat{\widehat{\mu}}
\def\sumin{\sum_{i=1}^n}

\def\Deltahat{\widehat{\Delta}}
\def\nhalf{n^{1/2}}
\def\nnhalf{n^{-1/2}}

\def\supone{^{(1)}}
\def\supzero{^{(0)}}
\def\supa{^{(a)}}

\def\ninv{n^{-1}}

\def\bD{\mathbf{D}}

\definecolor{darkred}{RGB}{150,50,50}
\definecolor{brown}{RGB}{250,100,100}
\definecolor{green}{RGB}{000,150,100}
\definecolor{purple}{RGB}{200,000,250}

\def\blue{\color{blue}}

\def\blue{\color{blue}}

\def\Ical{\mathcal{I}}

\def\bbeta{\boldsymbol{\beta}}
\def\bbetahat{\widehat{\bbeta}}
\def\betaopt{\bbeta\subopt}

\def\Ghat{\widehat{G}}
\def\Hhat{\widehat{H}}

\def\etahat{\widehat{\eta}}

\def\sigmahat{\widehat{\sigma}}
\def\muhat{\widehat{\mu}}
\def\nuhat{\widehat{\nu}}

\usepackage{threeparttable, booktabs}

\begin{document}

%\title{Note}
\begin{center}
{\LARGE \bf 
Federated Surrogate Evaluation: Integrating Evidence from Multiple Randomized Clinical Trials}

{Tian Jiang} \\
{Division of Biostatistics, Department of Population Health Sciences, University of Utah, SLC, UT 84108, U.S.A.}\\
 
{Jincheng Shen}\\
{Division of Epidemiology, Department of Internal Medicine, University of Utah, SLC, UT 84108, U.S.A.}\\
 
 {Layla Parast }\\
{Department of Statistics and Data Sciences, The University of Texas at Austin, Austin, TX 78712, U.S.A.}\\
 
 {Xuan Wang }\\
{Division of Biostatistics, Department of Population Health Sciences, University of Utah, SLC, UT 84108, U.S.A.}\\
{xuan.wang@utah.edu}

\end{center}

\section*{Abstract}
In randomized clinical trials (RCTs), surrogate biomarkers, such as glomerular filtration rate (GFR) decline, are important for accelerating drug development by providing early indicators of long-term outcomes, such as chronic kidney disease (CKD) progression. Validating surrogate endpoints is essential before they can be used to make inference for the primary outcome. However, surrogate evaluation is frequently hindered by limited sample sizes in individual trials. While multi-site collaboration can address these limitations, data privacy regulations typically prohibit the sharing of individual-level data and heterogeneity exists across patient cohorts. We propose a one-shot federated learning framework that uses site-level summary statistics from multiple randomized trials to improve estimation of a surrogacy measure in a pre-specified main trial. To facilitate valid inference after data-adaptive site screening, each participating site locally divides its observations into independent screening and inference samples and transmits summaries from both samples in a single communication round. Screening is performed using only the screening summaries, while estimation and confidence-interval construction use only the independent inference summaries. For a fixed number of candidate trials, we establish asymptotically valid inference under appropriate compatibility and regularity conditions. Importantly, valid inference does not require recovery of every compatible trial; omission of compatible trials affects efficiency but not validity. Simulation studies evaluate the finite-sample performance of the proposed methods, and the method is illustrated using randomized trials from the Chronic Kidney Disease Epidemiology Collaboration (CKD-EPI). 
\bigskip

\noindent{\bf Keywords:} Federated learning; Surrogate marker; Proportion of treatment effect explained; Randomized clinical trial.

\setstretch{1.5}
\section{Introduction}
Surrogate endpoints and biomarkers provide cost-effective and early substitutes for primary clinical outcomes, which often require costly measurements or long follow-up periods.
Across the world, regulatory agencies allow for drug approval based on evidence of an effect on a surrogate marker or endpoint, often expediting drug development and access for patients in need. For example, in the United States, the Food and Drug Administration allows for such approval through the Accelerated Approval Program \citep{FDAlist}. To ensure that surrogate-based decisions about treatment efficacy accurately reflect true treatment efficacy with respect to the primary outcome, it is crucial that only validated surrogates be used for such decisions. However, surrogate validation is complex, and for rare diseases in particular, may be infeasible due to limited sample sizes in single trials. Multicenter clinical studies offer the opportunity to leverage data across institutions to overcome this fundamental challenge. That is, by aggregating information %data 
across multiple trials, we can achieve efficiency gain for surrogacy measure estimation while accounting for heterogeneity %maintaining generalizability 
across diverse populations and institutions. This captures our primary goal: to evaluate a surrogate marker in a specific trial by leveraging information available from a large number of external trials. 
% This captures our primary goal: to evaluate a surrogate marker in a specific trial leveraging information from a large number of other trials that is available. 
Such distributed data introduce computational, ethical and regulatory challenges for centralized analysis. In particular, data privacy concerns often prohibit the sharing of individual-level data across institutions, even within the same healthcare system \citep{malin2013}. Thus, the process by which the additional data are leveraged must adhere to these privacy restrictions.

There is a vast literature on statistical methods for quantifying the effectiveness of a surrogate marker in predicting the treatment effect on a long-term primary outcome in a single clinical trial. Following the criteria for a valid surrogate marker initially suggested by \cite{prentice1989surrogate}, both model-based \citep{freedman1992sample,wang2002measure} and nonparametric \citep{parast2016,wang2020model} methods have been proposed. For example, \cite{wang2020model} proposed a model-free approach to quantify the proportion of the treatment effect on the primary outcome that can be explained by the treatment effect on a potential surrogate (PTE), by finding an optimal transformation of the surrogate.  %In the multiple trials setting, 
In settings with multiple trials, 
meta-analytic surrogate evaluation approaches have been proposed, but often rely on restrictive %strict 
parametric assumptions and may require access to individual-level data \citep{buyse2000validation,daniels1997meta,gail2000meta}. Extending existing surrogate evaluation methods to settings with multiple heterogeneous trials and privacy restrictions remains undeveloped and nontrivial. Our ultimate aim is to improve upon the $\PTE$ estimate of surrogacy \citep{wang2020model} for a specific main site/trial of interest by efficiently and securely integrating evidence from a large number of clinical trials.

Distributed algorithms provide a natural framework for data integration through divide-and-conquer strategies, in which computation is distributed across multiple machines and the final estimator aggregates local inference to improve scalability. Various statistical methods have been developed for distributed inference, such as M-estimation and regularized regression \citep{Zhang2013distributed, Zhang2015distributed}, principal component analysis \citep{chen2021distributedpca} and nonparametric aggregation \citep{liu2021fusion}.
Classical distributed methods focus on computational scalability and 
%data across sites are often assumed to be roughly IID splits of some global population. 
often assume that data across sites are approximately i.i.d samples from a common population.
The homogeneity assumption often fails %when dealing with a large number of sites 
when data are collected from heterogeneous sites so that simple averaging methods may perform poorly relative to combined analysis.
Federated learning (FL) is a privacy-preserving type of distributed learning, where multiple institutions (or data holders) collaboratively train a shared model without exchanging %raw 
individual-level data, which offers a promising solution to integrate data from multiple RCTs while preserving data privacy, an increasingly important aspect in biomedical research \citep{jordan2018distributed}. In addition, FL methods have been extended to accommodate heterogeneity while addressing privacy and data-governance constraints \citep{mcmahan2017federated, Li2020federated} where only summary data can be shared between sites. For example, \cite{duan2022distributed} introduced a common parameter of interest and site-specific nuisance parameters to partially accommodate heterogeneity.
Recent applications in biomedical research
have demonstrated the potential of federated learning for prediction \citep{dayan2021}, medical imaging \citep{guan2024image}, and the design of dynamic treatment rules \citep{zhou2024dtr}. 

In practice, substantial heterogeneity across sites often exists. Differences in underlying distributions or measurement mechanisms may lead to incompatible local estimates, where naive aggregation is unreliable. Under the majority rule that most data sources share the same parameter of interest, aggregation methods can yield consistent estimation \citep{guo2025robust,chen2014distributed, wang2023fusion}. 
Individualized fusion learning \citep{shen2020fusion} further refines aggregation by adaptively screening site-specific information to selectively borrow strength from a subset of sites that share similarity with the main site of interest.

In this paper, under the same setting as \cite{duan2022distributed} and \cite{shen2020fusion} in which there is a main site of interest, we develop a one-shot federated framework for estimating the PTE in a pre-specified main trial by selectively borrowing information from compatible external trials. The proposed approach differs from common-parameter federated learning because it targets the main-trial parameter and does not require a majority of trials to share that target \citep{guo2025robust}. It also differs from standard oracle-screening arguments \citep{shen2020fusion} by separating screening from inference through local sample splitting. Each site transmits screening and inference summaries in a single communication round. The screening summaries determine a target-specific subset of candidate trials, whereas the independent inference summaries are used for estimation and confidence-interval construction. Our theoretical results are developed for a fixed number of candidate trials. They establish asymptotically valid inference under selection purity and appropriate regularity and compatibility conditions, without requiring all compatible trials to be selected. Specifically, we propose the Screened Inverse Variance Weighted (SIVW) estimator that selects relevant trials from a large set of candidate trials to form an inverse variance weighted (IVW) estimator of the nonparametric $\PTE$ defined by \citet{wang2020model}. We also propose an alternative $\PTE$ estimator via a spline approximation of the optimal transformation,  site selection/screening, and integration, named the Screened Combined Quasi-OLS (SCQOLS) estimator. The two screened estimators are further combined through a convex combination to %achieve higher efficiency compared to each estimator alone. 
improve estimation efficiency relative to either component estimator. 

The rest of this paper is organized as follows. In Section \ref{sec:method}, we review the optimal transformation and surrogacy measure, PTE, for surrogate evaluation of \cite{wang2020model} for a single trial, and describe the proposed federated learning method for PTE estimation with multiple trials. Theoretical properties of the proposed estimators are studied. The finite-sample performance of the proposed estimators is evaluated in simulation studies in Section \ref{sec:sim}. We illustrate the proposed method by analyzing the RCTs from the Chronic Kidney Disease Epidemiology Collaboration in Section \ref{sec:app}. Some conclusions and discussions are given in Section \ref{discuss}.

\section{Method} \label{sec:method}

\subsection{Notation} \label{sec:pte}

% \subsubsection{Notation and definition}
Let $Y$ denote the primary outcome of interest and $S$ the surrogate marker. Our approach can handle both discrete and continuous $Y$ and $S$. For a discrete biomarker $S$, either ordinal or categorical, the corresponding density functions can be replaced by probability mass functions. Let $A$ be the randomly assigned treatment indicator with $A=1$ for the treatment arm and $A=0$ for the control arm. 
Under the standard causal inference framework,  denote $\{Y\supa , S\supa \}$ as the potential outcome and surrogate marker in trial arm $A=a$. 
Note that the potential outcomes under both treatment assignments,
$(Y\supone, S\supone)$ and $(Y\supzero, S\supzero)$, cannot be observed simultaneously for an individual, $Y=AY^{(1)} + (1-A)Y^{(0)}$ and $S=AS^{(1)} + (1-A)S^{(0)}$ by consistency. The trial dataset consists of $n$ independent and identically distributed observations $\{\bD_i = (Y_i, S_i, A_i), i = 1, ..., n\}$. 
In clinical trials, the treatment effect on $Y$ is denoted by $\Delta=\mu_1 - \mu_0$, where $\mu_a = \EE[Y\supa] = \EE[Y \mid A = a]$. We assume that $\Delta > 0$ and $\PP(A = 1) = 0.5$.

We consider $K+1$ clinical trials with a main trial of primary interest denoted as site 0. Individual-level data $\bD_0$ are available  at site 0 while only summary statistics from the remaining  $K$ sites $\bD=\{\bD_1, ..., \bD_K\}$ can be shared with the main site due to privacy and security constraints. The total sample size of all $K+1$ sites is $N=\sum_{k=0}^{K} n_k$ with the sample size of $\bD_k$, $n_k\rightarrow \infty$, $k=0,1,\dots, K$.  Let \(
n=\min_{0\leq k\leq K }\{n_k\},\ \frac{n_k}{n} \to \rho_k \in (0,\infty).
\)

At site $k$, write
\[
\bD_k = \bD_k^{S} \cup \bD_k^{I},
\qquad
\bD_k^{S} \cap \bD_k^{I} = \varnothing,
\]
where $S$ denotes the screening sample; $I$ denotes the inference sample. Assume
\(
\frac{n_k^{S}}{n_k} \to \pi \in (0,1),
\frac{n_k^{I}}{n_k} \to 1-\pi.
\)
Let \(
n^S=\min_{0\leq k\leq K }\{n^S_k\},\ \frac{n^S_k}{n^S} \to \rho_k \in (0,\infty), n^I=\min_{0\leq k\leq K }\{n^I_k\},\ \frac{n^I_k}{n^I} \to \rho_k \in (0,\infty).
\)
In an RCT, the split should preferably be stratified by treatment arm.

We develop two estimators for integrative surrogate evaluation across multiple trials in Sections \ref{sivw} and Section \ref{ols}, respectively. In Section \ref{combine} we combine these two estimators to get a more efficient estimator for the surrogacy measure PTE. 

\subsection{Screened Inverse Variance Weighted (SIVW) estimator of PTE}
\label{sivw}

\subsubsection{Optimal Transformation and PTE in a Single RCT}\label{single}

In this section, we first review the single trial PTE proposed by \citet{wang2020model}. Here, the surrogacy of $S$ is evaluated by identifying the optimal function of $S$, $\gopt(\cdot)$, that approximates the primary outcome $Y$ by minimizing the mean squared error loss function
\begin{eqnarray}
\Lscr_{\mbox{\tiny oracle}}(g) = \EE\left[(Y\supone - Y\supzero)-\{ g(S\supone)- g(S\supzero)\}\right]^2 . \label{pte:loss}
\end{eqnarray}
Under a working independence assumption, $(Y^{(1)}, S^{(1)}) \perp  (Y^{(0)}, S^{(0)})$, and the constraint $\EE [Y - g(S) | A = 0] = 0$ for identifiability, the optimal function $\gopt(\cdot)$ has a closed form
\begin{equation*}
\gopt(s) = m(s) + \frac{\lambda \dot{F}_0(s)}{\dot{F}_0(s)  + \dot{F}_1(s) } = m(s) + \lambda \Psc_0(s) ,
\label{optimalfunction}
\end{equation*}
where
$m(s) = \EE[Y \mid S = s] = m_1(s)\Psc_1(s)+m_0(s)\Psc_0(s)$, $m_a(s) = \EE[Y\supa   \mid S\supa =s]$,
$\dot{F}_a(s) = d F_a(s)/ds$ and $F_a(s)$ are the respective density and cumulative distribution functions of $S\supa $, $\Psc_a(s) = \dot{F}_a(s)/\{\dot{F}_0(s)+\dot{F}_1(s)\} = \PP(A = a \mid S = s)$, and
$$
\lambda = \frac{\mu_0-\int m(s)d F_0(s)}{\int  \Psc_0(s) dF_{0}(s) } = \frac{\int \{m_0(s)-m_1(s)\}\Psc_1(s)d{F}_0(s)}{\int  \Psc_0(s) d{F}_{0}(s) }.
$$
The surrogacy measure is then defined as the proportion of treatment effect on the primary outcome explained by the  surrogate (PTE)
\begin{align*}
    \PTE_g=\Delta_{\gopt(S)}/\Delta,
\end{align*}
where $\Delta_{\gopt(S)}=\EE[\gopt(S\supone)-\gopt(S\supzero)]$ denotes the treatment effect on the transformed surrogate.

The optimal transformation $\gopt(s)$ and $\PTE_g$ can be fully nonparametrically estimated using kernel smoothing, with variance estimation by resampling methods. In our setting with multiple trials, we will denote the PTE estimated using this method within site $k$ as $\PTEhat_{g,k}$, i.e., the local PTE, and its variance estimate as $\sigmahat_{g,k}^2$. \citet{wang2020model} established the consistency and asymptotic normality of the resulting estimate such that $n_k^{1/2}(\PTEhat_{g,k} - \PTE_k)$ converges in distribution to $N(0,\sigma_{g,k}^2)$ with $\sigma_{g,k}^2$ derived formally in \citet{wang2020model}.

From now on, let $\hat{\theta}_k$ be a generic estimator for the parameter $\theta_k\in\RR^d$ of interest in site $k$. %While our ultimate interest will be in $\theta=\PTE$, 
Although our primary interest is PTE estimation, $\theta=\PTE$, we purposefully formulate our proposed methods for a general $\theta$. Suppose that this estimator is such that:
\begin{align*}
n_k^{1/2} (\hat\theta_k-\theta_k)\rightsquigarrow N(0 , \sigma^2_k),  
\end{align*}
where the asymptotic variance $\sigma^2_k$ can be consistently estimated by $\sigmahat^2_k$. Write $\hat V_k=\sigmahat^2_k/n_k$.
Since the parameter for the main site, $\theta_0$, is of primary interest, we aim to jointly analyze surrogacy using all the sites similar to the main site. That is, we want to borrow information from other similar sites to improve the inference on the main site. Most of
the literature on FL assumes there is a common parameter in all the sites \citep{duan2022distributed} or that the majority of the sites have the same parameter \citep{guo2025robust}. We do not assume either. Instead, we propose to first implement site screening to identify sites with parameter of interest the same as $\theta_0$ as follows.

\subsubsection{Proposed Site Screening} \label{sec:screen}

If all site parameters $\theta_k, k=0, ... , K$ are the same, the traditional inverse variance weighted estimator is proved to be as efficient as the estimator pooling the data from all the sites together 
under appropriate regularity conditions in the meta-analysis literature \citep{lin2010relative}. 
However, in practice we often observe heterogeneity among considered sites. \cite{shen2020fusion} proposed a fusion learning approach “iFusion” for drawing site-specific inference by fusing local learnings from relevant sites or data sources through adaptive combination of Confidence Distributions. 
% Particularly, they designed a screening weight for each site to be selected or not to the combined estimator. 
In particular, they introduced site-specific screening weights to determine whether each site should contribute to the combined estimator.
They provided asymptotic oracle-based inference under fixed $K$, separation conditions, and supplemented their theoretical results with an empirically motivated bootstrap calibration for moderate sample sizes. % for statistical inference without theoretical justification. 
However, the same data are used for site screening and subsequent estimation, inducing dependence between the screening weights and local estimators. The variance estimator does not explicitly account for this dependence, potentially compromising confidence interval coverage in finite samples.
Here we propose a federated learning method for surrogacy measure PTE with site selection purity and valid asymptotic normality through sample splitting. 

Define
\[
\mathcal{I}_0
=
\{k \in \{0,\ldots,K\} : \theta_k = \theta_0\}.
\]
Here $0 \in \mathcal{I}_0$. Site $k$ is %called a {compatible site} 
considered compatible if $k \in \mathcal{I}_0$ and incompatible otherwise. %Otherwise, it is called an {incompatible sites}. 
Let $w_k$ be the screening weight for site $k$, with value 1 if the site is a compatible site, 0 otherwise. The screening weight is estimated using the screening samples from the sites, as follows.

From ${\bD}_k^{S}$, calculate
\(
\hat{\theta}_k^{S}
\)
and a direct estimate of its variance,
\(
\widehat{V}_k^{S}.
\)
For scalar PTE, define
\[
T_{k,n}^{S}
=
\frac{\left|\hat{\theta}_k^{S}-\hat{\theta}_0^{S}\right|}
{\sqrt{\widehat{V}_k^{S}+\widehat{V}_0^{S}}}.
\]
For a vector parameter, use
\(
T_{k,n}^{S}
=
\left[
(\hat{\theta}_k^{S}-\hat{\theta}_0^{S})^{\top}
(\widehat{V}_k^{S}+\widehat{V}_0^{S})^{-1}
(\hat{\theta}_k^{S}-\hat{\theta}_0^{S})
\right]^{1/2}.
\)
Then define
\begin{equation}
\hat{w}_0=1,\
\hat{w}_k
=
I\{T_{k,n}^{S}\le \lambda_n\},\
k=1,\ldots,K,\ 
\text{and}\
\widehat{\mathcal{I}}
=
\{k:\hat{w}_k=1\}.\label{weight}
\end{equation}
The threshold $\lambda_n$ may be a fixed constant, selected from a fixed bounded grid using only the screening sample, or specified as a slowly changing sequence. The important condition for purity will be
\(
\lambda_n = o_p\!\left(\sqrt{n^S}\right),
n^S = \min_k n_k^S.
\)
If the cross-validation chooses $\lambda_n$ from a fixed finite grid, then
\(
\lambda_n = O_p(1),
\)
which satisfies this automatically. The separation condition is 
$
\delta
=
\min_{k \notin \mathcal{I}_0}
\left\|\theta_k-\theta_0\right\|
>0.  
$ 

Ideally, the selected set $\widehat{\mathcal{I}}$ should be \emph{pure}, containing no incompatible sites, and, ideally, \emph{complete}, containing all compatible sites; purity guards against bias, whereas completeness affects only efficiency. In the following proposition, we show that purity holds under $\lambda_n = o_p(\sqrt{n^S})$, and that completeness additionally requires $\lambda_n \xrightarrow{p} \infty$.

\paragraph{Proposition 1 (Selection purity and optional completeness).}
Suppose that: $K$ is fixed; for every $k$,
    \(
    \hat{\theta}_k^S-\theta_k
    =
    O_p\!\left\{(n_k^S)^{-1/2}\right\};
    \)
    the variance of $\hat{\theta}_k^S$ is consistently estimated;
    the compatible set is
    \(
    \mathcal{I}_0
    =
    \{k:\theta_k=\theta_0\};
    \)
    the separation condition
    \(
    \delta
    =
    \min_{k\notin\mathcal{I}_0}
    \|\theta_k-\theta_0\|
    >0
    \)
    holds;
    the screening threshold satisfies
    \(
    \lambda_n
    =
    o_p\!\left(\sqrt{n^S}\right).
    \)
Then
\[
P\!\left(\widehat{\mathcal{I}}\subseteq\mathcal{I}_0\right)\to1.
\]
If, in addition,
\(
\lambda_n \xrightarrow{p} \infty,
\)
then
\[
P\!\left(\widehat{\mathcal{I}}=\mathcal{I}_0\right)\to1.
\]

% If $\lambda_n\to\lambda<\infty$,
If $\lambda_n$ converges to a finite constant, some
compatible sites may be omitted with
nonvanishing probability, but asymptotic selection purity is preserved. %still holds.

\paragraph{Proof of Proposition 1.}

For an incompatible site $k\notin\mathcal{I}_0$, let
\(
d_k=\theta_k-\theta_0,\
\|d_k\|\ge\delta.
\)
Since
\[
\hat{\theta}_k^S-\hat{\theta}_0^S
=
d_k
+
O_p\!\left\{(n^S)^{-1/2}\right\},
\]
and
\[
\widehat{V}_k^S+\widehat{V}_0^S
=
O_p\!\left\{(n^S)^{-1}\right\},
\]
it follows that
\[
T_{k,n}^S
=
\Omega_p\!\left(\sqrt{n^S}\right).
\]
Therefore, if
\(
\lambda_n
=
o_p\!\left(\sqrt{n^S}\right),
\)
then
\[
P(\hat{w}_k=1)
=
P(T_{k,n}^S\le\lambda_n)
\to0.
\]
Because $K$ is fixed,
\[
P\!\left(\widehat{\mathcal{I}}\nsubseteq\mathcal{I}_0\right)
\le
\sum_{k\notin\mathcal{I}_0}
P(\hat{w}_k=1)
\to0,
\]
and thus, purity holds. For $k\in\mathcal{I}_0$,
\(
\theta_k-\theta_0=0,
\)
and hence
\[
T_{k,n}^S=O_p(1).
\]
If
\(
\lambda_n\xrightarrow{p}\infty,
\)
then
\[
P(\hat{w}_k=0)
=
P(T_{k,n}^S>\lambda_n)
\to0.
\]
Again, because $K$ is fixed, all compatible sites are selected with probability tending to one.

\subsubsection{Proposed Screened Inverse Variance Weighted (SIVW) Estimator}\label{screening}

Having obtained the selected set $\widehat{\mathcal{I}}$ from the screening samples, we now construct our estimator by inverse-variance weighting the selected sites, using the independent inference samples. Specifically, only the inference samples, we calculate the site-specific estimates
\(
\hat{\theta}_k^{I}
\)
and their corresponding variance estimator
\(
\widehat{V}_k^{I}
\).
We define the SIVW estimator,
\[
\hat{\theta}_{\mathrm{SIVW}}^{I}
=
\frac{
\displaystyle\sum_{k\in\widehat{\mathcal{I}}}
(\widehat{V}_k^{I})^{-1}\hat{\theta}_k^{I}
}{
\displaystyle\sum_{k\in\widehat{\mathcal{I}}}
(\widehat{V}_k^{I})^{-1}
}.
\]
Its selected-set variance estimator is
\[
\widehat{V}_{\mathrm{SIVW}}^{I}
=
\left\{
\sum_{k\in\widehat{\mathcal{I}}}
(\widehat{V}_k^{I})^{-1}
\right\}^{-1}.
\]

\begin{theorem}[Valid split-sample inference after site screening]\label{theorem1}
Suppose $K$ is fixed; the site-specific samples are mutually independent; the screening samples are independent of the inference samples; site $0$ is always included in $\widehat{\mathcal{I}}$; the screening procedure satisfies
    \(
    P(\widehat{\mathcal{I}}\subseteq\mathcal{I}_0)\to1;
    \) for every $k$,
    \(
    \frac{\hat{\theta}_k^{I}-\theta_k}
    {\sqrt{V_k^{I}}}
    \rightsquigarrow
    N(0,1)
    \);  the variance estimators satisfy
    \(
    {\widehat{V}_k^{I}}/
    {V_k^{I}}
    \xrightarrow{p}
    1.
    \)
Then
\[
\frac{\hat{\theta}_{\mathrm{SIVW}}^{I}-\theta_0}
{\sqrt{\widehat{V}_{\mathrm{SIVW}}^{I}}}
\rightsquigarrow
N(0,1).
\]
Consequently,
\[
CI_{\mathrm{SIVW}}
=
\left[
\hat{\theta}_{\mathrm{SIVW}}^{I}
-
z_{1-\alpha/2}
\sqrt{\widehat{V}_{\mathrm{SIVW}}^{I}},
\;
\hat{\theta}_{\mathrm{SIVW}}^{I}
+
z_{1-\alpha/2}
\sqrt{\widehat{V}_{\mathrm{SIVW}}^{I}}
\right]
\]
satisfies
\[
P\!\left(
\theta_0\in CI_{\mathrm{SIVW}}
\right)
\to
1-\alpha.
\]

\end{theorem}
\noindent The proof is provided in Appendix \ref{th1}. This fixed-K, split-sample purity theorem gives valid inference under no asymptotically non-negligible false inclusions of incompatible sites.

For the PTE application,
\(
\hat{\theta}_k^{I}
=
\widehat{\mathrm{PTE}}_{g,k}^{\,I}, \widehat{\mathcal{I}}=\widehat{\mathcal{I}}_g
\). Our proposed federated learning algorithm is summarized as follows.

\begin{enumerate}[label=\textbf{Step \arabic*.}, leftmargin=*, align=left, itemsep=3pt, topsep=4pt]

\item \textbf{Local computation.}
Each site splits its data into screening and inference subsets and computes
\(
\left(
\widehat{\mathrm{PTE}}_{g,k}^{\,S},
\widehat{V}_{g,k}^{\,S},
\widehat{\mathrm{PTE}}_{g,k}^{\,I},
\widehat{V}_{g,k}^{\,I}
\right).
\)
All four summaries are transmitted to the main site in one communication round. When cross-validation is used to select the screening threshold, the corresponding fold-specific PTE estimates, variance and covariance estimates, and estimated transformation functions are also transmitted in the same communication round.

\item \textbf{Screening.}
The main site uses only
\(
\left(
\widehat{\mathrm{PTE}}_{g,k}^{\,S},
\widehat{V}_{g,k}^{\,S}
\right)
\)
to construct
\(
\widehat{\mathcal{I}}_g.
\)

\item \textbf{Estimation and inference.}
The main site uses only
\(
\left(
\widehat{\mathrm{PTE}}_{g,k}^{\,I},
\widehat{V}_{g,k}^{\,I}
\right),
k\in\widehat{\mathcal{I}}_g,
\)
to construct the split-sample SIVW estimator and confidence interval.

\end{enumerate}

\noindent Thus, the proposed Screened Inverse Variance Weighted (SIVW) estimator of the PTE borrows information only from sites deemed compatible with the main site, requires only a single round of communication of site-level summary statistics, and, by Theorem~\ref{theorem1}, yields asymptotically valid confidence intervals whenever the screening step is pure.

\subsection{Screened Combined Quasi-OLS (SCQOLS) estimator}\label{ols}
The proposed SIVW estimator in the prior section may not perform as well as the analysis pooling all patient-level data together when studying rare conditions e.g., a small number of events can lead to instability in variance estimates and inflated standard errors \citep{duan2022distributed}. In these cases, we propose to modify the single-site estimation by an approximation of the transformation function with a spline basis expansion, such that
the transformation and corresponding PTE have simple forms. Then, we combine all the needed information from selected sites for the joint surrogacy measure estimation, described in detail below.

\subsubsection{Approximate Optimal Transformationin a Single Trial}\label{sec:pteols}

Unlike \citet{wang2020model}, we approximate the optimal transformation $\gopt(S)$ by a spline basis expansion with $p$-dimensional basis $\Phi=(\phi_{1}(S),\phi_{2}(S),...,\phi_{p}(S))$.  We describe our proposed spline-based method in a single trial setting first, and then extend it to the multiple-trial setting in the next section. With this approximation, the loss function (\ref{pte:loss}) becomes
\begin{equation}
L_{oracle} (\bbeta) =\EE\left[(Y\supone - Y\supzero)-(\bbeta^{\top}\Phi\supone-\bbeta^{\top}\Phi \supzero)\right]^2,  \label{qols:loss}
\end{equation}
where $\bbeta$ is a $p$-dimensional coefficient vector. Since $(Y\supone, {S}\supone)$ and $(Y\supzero, {S}\supzero)$ cannot be observed simultaneously for an individual, the correlation between $(Y\supone, {S}\supone)$ and $(Y\supzero, {S}\supzero)$ is not identifiable. Therefore, we minimize $L_{oracle}(\bbeta)$ under the working independence assumption: $(Y^{(1)}, {S}^{(1)}) \perp  (Y^{(0)}, {S}^{(0)}).$
It follows that $L_{oracle}(\bbeta)$ is reduced to 
\begin{eqnarray*}
L(\bbeta) \!\!\!&=& \!\!\! \EE[\{Y\supone \!-\!\bbeta^{\top}\Phi \supone\}^2 + \{Y\supzero\!-\!\bbeta^{\top}\Phi \supzero\}^2] -2 \EE[Y\supone\! -\!\bbeta^{\top}\Phi \supone]\EE[Y\supzero\! -\!\bbeta^{\top}\Phi \supzero ].\label{loss1}
\end{eqnarray*}
Taking the derivative of $L(\bbeta) $ with respect to $\bbeta$,  we obtain the closed form solution from the first order condition,
\begin{align}
\betaopt =&\left\{ \EE[\Phi^{(1)}(\Phi^{(1)})^{\top}]+\EE[\Phi^{(0)}(\Phi^{(0)})^{\top}] -\EE[\Phi^{(1)}]\EE[(\Phi^{(0)})^{\top}]-\EE[\Phi^{(0)}]\EE[(\Phi^{(1)})^{\top}]\right\}^{-1}\nonumber\\ 
&\times \left\{ \EE[Y^{(1)} \Phi^{(1)}  ]+\EE[Y^{(0)} \Phi^{(0)} ] -\EE[Y^{(1)}]\EE[ \Phi^{(0)}]-\EE[Y^{(0)}]\EE[ \Phi^{(1)} ]\right\}\nonumber\\ 
=& \left(\nu_{1,\Phi}+\nu_{0,\Phi}-\mu_{1,\Phi}\mu_{0,\Phi}^{\top}-\mu_{0,\Phi}\mu_{1,\Phi}^{\top}\right)^{-1} \left(\nu_{1,Y\Phi}+\nu_{0,Y\Phi} -\mu_{1}\mu_{0,\Phi}-\mu_{0}\mu_{1,\Phi}\right),\label{betaform}
\end{align}
where $\mu_{a}=\EE[Y^{(a)}]$, $\mu_{a,\Phi}=\EE[\Phi^{(a)}]$, $\nu_{a,\Phi}= \EE[\Phi^{(a)}(\Phi^{(a)})^{\top}]$, and $\nu_{a,Y\Phi}=\EE[Y^{(a)} \Phi^{(a)}  ]$  for $a=0,1$.
Then the optimal function of the surrogate is approximated by
\begin{align*}
g(\Phi)=\betaopt^{\top}  \Phi .
\end{align*} 
The corresponding  $\PTE$ is defined as 
\begin{align*}
    \PTE_{b}=\Delta_{g(\Phi)}/\Delta,\ \Delta_{g(\Phi)}=\EE[g(\Phi\supone)-g(\Phi\supzero)].
\end{align*}

A simple plug-in estimator for $\betaopt$ can be constructed  as
\begin{align}
\bbetahat =&\left(\nuhat_{1,\Phi}+\nuhat_{0,\Phi}-\muhat_{1,\Phi}\muhat_{0,\Phi}^{\top}-\muhat_{0,\Phi}\muhat_{1,\Phi}^{\top}\right)^{-1} \left(\nuhat_{1,Y\Phi}+\nuhat_{0,Y\Phi} -\muhat_{1}\muhat_{0,\Phi}-\muhat_{0}\muhat_{1,\Phi}\right),\label{betaest}
\end{align}
where 
\begin{align*}
\muhat_{a} =&\sum_{i=1}^n\{I(A_i=a)Y_i\}/ \sum_{i=1}^n I(A_i=a),\\
\muhat_{a,\Phi} =&\sum_{i=1}^n\{I(A_i=a)\Phi_i\}/ \sum_{i=1}^n I(A_i=a),\\
\nuhat_{a,\Phi} =& \sum_{i=1}^n\{I(A_i=a) \Phi_i  \Phi_i ^{\top}\}/\sum_{i=1}^n I(A_i=a),\\
\nuhat_{a,Y\Phi}=&\sum_{i=1}^n\{I(A_i=a) Y_i\Phi_i\}/ \sum_{i=1}^n I(A_i=a).
\end{align*}
Correspondingly, we obtain the estimator of the optimal transformation $g(\Phi)=\betaopt^{\top}\Phi$,
\begin{align}
\ghat(\Phi)= \bbetahat ^{\top}\Phi.
\label{ghat}
\end{align}
Under mild regularity conditions, we can show that $\ghat(\Phi)$ converges in probability to $g(\Phi)= \betaopt^{\top}\Phi$, and
$\nhalf[\ghat(\Phi)-g(\Phi)] = \nnhalf \sumin  U_{\bbeta}(\bD_i)^{\top}\Phi+ o_p(1)$ converges in distribution to a mean zero Gaussian process in $S$, where $U_{\bbeta}(\bD_i)$ is the influence function for $\bbetahat$. With the estimated optimal transformation $\ghat(\Phi)$ in (\ref{ghat}), we propose a quasi-OLS (QOLS) estimator for the $\PTE$,
$$\PTEhat_{b} = \Deltahat_{\ghat(\Phi)} / \Deltahat = (\muhat_{1,\Phi}-\muhat_{0,\Phi})^\top\bbetahat/(\muhat_1 - \muhat_0),$$ 
where $\Deltahat_{g(\Phi)}= \muhat_{1, g(\Phi)}  - \muhat_{0, g(\Phi)}$ and $\muhat_{a,g(\Phi)} = \ninv_a \sum_{i: A_i=a}  \ghat(\Phi_i)= \muhat_{a,\Phi}^\top\bbetahat$.
Since $\PTEhat_b = (\muhat_{1,\Phi}-\muhat_{0,\Phi})^\top\bbetahat/\Deltahat$ is a smooth function of estimated coefficient vector $\bbetahat$, treatment-specific surrogate moments and treatment effect, its asymptotic distribution can be derived using the delta method based on their joint asymptotic distribution.
Specifically, $\nhalf(\PTEhat_b-\PTE_b)\rightsquigarrow N(0,\sigma_b^2)$, where $\sigma_b^2$ is the asymptotic variance of $\PTEhat_b$. The variance estimation of $\PTEhat_b$ can also be obtained by plug-in estimation or resampling methods. Details can be found in Appendix \ref{qolsproof} of the Supplementary Material.

\subsubsection{Screened Combined Quasi-OLS (SCQOLS) estimator}\label{scqols}

We now use the proposed QOLS estimator from the prior section within each site to define the screening weights
$w_k$ based on the distance between the main site estimate $\PTEhat_{b,0} $ and $\PTEhat_{b,k} $ at site k, $k =1, ..., K$, following the formula (\ref{weight}) for SIVW. Alternatively, one can screen sites based on the distance between coefficient estimates, $\bbetahat_k$, with the assumption that equality of the screened coefficient vector implies equality of the population SCQOLS target under pooling. The screening weight estimator is denoted as $\hat w_{b,k}$. The compatible set is denoted as
    \(
    \mathcal{I}_{b,0}
    =
    \{k:\PTE_{b,k}=\PTE_{b,0}\}
    \), and the selected set is denoted as $\hat{\mathcal{I}}_{b}$. The selection purity and optional completeness can be established similarly to Proposition 1.

We propose a combined estimator for $\bbeta$ by aggregating the site-specific moments appearing in formula (\ref{betaest}) based on the inference samples,
\begin{align}
    \bbetahat^{I} =& (\Hhat^I)^{-1} \Ghat^I,  \label{beta:scq}
\end{align}
where
\begin{align*}
\Hhat^I &= \sum_{a=0}^1\Bigg[ \frac{\sum_{k=0}^K \hat w_{b,k} n^I_{a,k}\nuhat_{a,\Phi,k}^I}{\sum_{k=0}^K \hat w_{b,k} n^I_{a,k}}-\frac{\sum_{k=0}^K \hat w_{b,k} n^I_{a,k}\muhat_{a,\Phi,k}^I}{\sum_{k=0}^K \hat w_{b,k} n^I_{a,k}}\Bigg(\frac{\sum_{k=0}^K \hat w_{b,k} n^I_{1-a,k}\muhat_{1-a,\Phi,k}^I}{\sum_{k=0}^K \hat w_{b,k} n^I_{1-a,k}}\Bigg)^{\top}\Bigg],\\
\Ghat^I &= \sum_{a=0}^1\Bigg[ \frac{\sum_{k=0}^K \hat w_{b,k} n^I_{a,k}\nuhat_{a,Y\Phi,k}^I}{\sum_{k=0}^K \hat w_{b,k} n^I_{a,k}}  -\frac{\sum_{k=0}^K \hat w_{b,k} n^I_{a,k}\muhat_{a,k}^I}{\sum_{k=0}^K \hat w_{b,k} n^I_{a,k}}\frac{\sum_{k=0}^K \hat w_{b,k} n^I_{1-a,k}\muhat_{1-a,\Phi,k}^I}{\sum_{k=0}^K \hat w_{b,k} n^I_{1-a,k}}\Bigg],
\end{align*}
and $n_{a,k}^I$ is the sample size of treatment group $a$ at the $k$-th site in the inference sample. Here, the site-specific moments, $\muhat_{a,k}^I$, $\muhat_{a,\Phi,k}^I$, $\nuhat_{a,\Phi,k}^I$, and $\nuhat_{a,Y\Phi,k}^I$, are calculated from the inference sample at site $k$, as defined in Section \ref{sec:pteols}.
Correspondingly, the joint estimator of the transformation function can be obtained as
\begin{align}
\ghat^{I}(\Phi)= \Phi^{\top}\bbetahat^{I}.
\label{ghatc}
\end{align}
Finally, we propose the Screened Combined Quasi-OLS estimator (SCQOLS) for $\PTE_b$ as
\begin{align*}
\PTEhat_b^{I}:=\PTEhat_{\ghat^{I}(\Phi)} = \Deltahat^{I}_{\ghat^{I}(\Phi)} / \Deltahat^{I}= (\muhat_{1,\Phi}^{I} - \muhat_{0,\Phi}^{I})^\top\bbetahat^{I}/\Deltahat^{I},
\end{align*}
where
\begin{align*}
    \Deltahat_{\ghat^{I}(\Phi)}^{I} &= \sum_{a=0}^1(-1)^{a+1}\frac{\sum_{k=0}^K \hat w_{b,k} n^I_{a,k}\muhat_{a,\ghat^{I}(\Phi),k}^I}{\sum_{k=0}^K \hat w_{b,k} n^I_{a,k}} = (\bbetahat^I)^{\top}\sum_{a=0}^1(-1)^{a+1} \frac{\sum_{k=0}^K \hat w_{b,k} n_{a,k}\muhat_{a,\Phi,k}^I}{\sum_{k=0}^K \hat w_{b,k} n_{a,k}}, \\
    \Deltahat^{I}&=\frac{\sum_{k=0}^K \hat w_{b,k} n^I_{1,k}\muhat_{1,k}^I}{\sum_{k=0}^K \hat w_{b,k} n^I_{1,k}} -\frac{\sum_{k=0}^K \hat w_{b,k} n^I_{0,k}\muhat_{0,k}^I}{\sum_{k=0}^K \hat w_{b,k} n^I_{0,k}}.
\end{align*}

For a fixed set of selected sites, from the construction we know that $\PTEhat_b^{I}$ is equivalent to a pooled estimator using individual-level inference data across those sites. The proposed algorithm for SCQOLS estimation is as follows.
%\paragraph{Step 1.} Estimate $\nuhat_a^k$, $\muhat_a^k$ $\muhat_{a,\Phi}^k$, $\nuhat_{a,Y\Phi}^k$ and compute $\bbetahat^k$ and $\PTEhat_b^k$ as well as their variance estimates on each site and transfer these summary statistics together with per-arm sample sizes $n_a^k$'s to the main site.
%
%\paragraph{Step 2.} Compute combined estimators $\bbetahat^{(c)}$ and $\PTEhat_b^{(c)}$ via component statistics such as $\Hhat$, $\Ghat$, $\muhat^{(c)}_a$ and $\muhat^{(c)}_{a,\Phi}$ based on site estimates of the selected sites. 

\begin{enumerate}[label=\textbf{Step \arabic*.}, leftmargin=*, align=left, itemsep=3pt, topsep=4pt]

\item  \textbf{Local computation.}
Each site splits its data into screening and inference subsets and computes $n_{a,k}^I$, and ($\hat \zeta_k^S, \PTEhat_{b,k}^S$, $\hat \zeta_k^I, \PTEhat_{b,k}^I$) as well as their variance and covariance estimates. Here \(
\zeta_k
=
\left(
\mu_{0,k},
\mu_{1,k},
\mu_{0,\Phi,k},
\mu_{1,\Phi,k},
\nu_{0,\Phi,k},
\nu_{1,\Phi,k},
\nu_{0,Y\Phi,k},
\nu_{1,Y\Phi,k}
\right)
\) is the vector of moments. All summaries are transmitted to the main site in one communication round.

\item  \textbf{Screening.}
The main site uses only
($\hat \zeta_k^S, \PTEhat_{b,k}^S$) and corresponding variance estimates to construct
\(
\widehat{\mathcal{I}}_b.
\)

\item  \textbf{Estimation and inference.}
The main site uses ($n_{a,k}^I$, $\hat \zeta_k^I, \PTEhat_{b,k}^I$) and corresponding variance and covariance estimates to construct the split-sample SCQOLS estimator and confidence interval.
\end{enumerate}

Because the screening and inference samples are independent, the selected set $\widehat{\mathcal{I}}_b$ can be treated as fixed when the inference samples are analyzed. The following theorem formalizes this and establishes the asymptotic validity of the split-sample SCQOLS confidence interval.

\begin{theorem}[Valid split-sample inference after site screening]\label{theorem2}
Suppose $K$ is fixed; the site-specific samples are mutually independent; the screening samples are independent of the inference samples; site $0$ is always included in $\widehat{\mathcal{I}}_b$; the screening procedure satisfies
    \(
    P(\widehat{\mathcal{I}}_b\subseteq\mathcal{I}_{b,0})\to1;
    \) asymptotic normality of pooled moments;
      the variances are nondegenerate and the variance estimators are consistent.
Write the corresponding population and sample SCQOLS functionals as
\(
\theta_{b,\mathcal{J}}
=
q(\zeta_{\mathcal{J}}),\
\hat{\theta}_{b,\mathcal{J}}^{\,I}
=
q(\hat{\zeta}_{\mathcal{J}}^{\,I}),
\)
where $q$ maps the pooled QOLS moments to the pooled $\PTE$ for a fixed subset \(
\mathcal{J}
\ \text{such that}\
0\in\mathcal{J}\subseteq\mathcal{I}_{b,0}
\), and $\hat{\theta}_b^{\,I}=q(\hat{\zeta}_{\hat{\mathcal{I}}_b}^{\,I})$. Assume further that the population PTE is preserved under pooling of any compatible subset containing the main site, i.e., $\theta_{b,\mathcal J}=q(\zeta_{\mathcal J})=\theta_{b,0}$ for every $\mathcal J$ such that $0\in\mathcal J\subseteq\mathcal I_{b,0}$. Then
\[
\frac{
\hat{\theta}_b^{\,I}-\theta_{b,0}
}{
\widehat{\operatorname{se}}\!\left(\hat{\theta}_b^{\,I}\right)
}
\rightsquigarrow
N(0,1).
\]
Moreover,
\[
\sup_{t\in\mathbb{R}}
\left|
P\!\left[
\left.
\frac{
\hat{\theta}_b^{\,I}-\theta_{b,0}
}{
\widehat{\operatorname{se}}\!\left(\hat{\theta}_b^{\,I}\right)
}
\le t
\,\right|\,
\mathcal{F}_n^{S}
\right]
-
\Phi(t)
\right|
\xrightarrow{p}
0.
\]
Consequently, the Wald interval
\[
CI_{b,n}
=
\left[
\hat{\theta}_b^{\,I}
-
z_{1-\alpha/2}
\widehat{\operatorname{se}}\!\left(\hat{\theta}_b^{\,I}\right),
\;
\hat{\theta}_b^{\,I}
+
z_{1-\alpha/2}
\widehat{\operatorname{se}}\!\left(\hat{\theta}_b^{\,I}\right)
\right]
\]
satisfies
\[
P\!\left(
\theta_{b,0}\in CI_{b,n}
\right)
\to
1-\alpha.
\]
\end{theorem}
The proof is in Appendix \ref{th2}. Theorem~\ref{theorem2} thus extends the guarantee of Theorem~\ref{theorem1} from the inverse-variance weighted estimator to the pooled SCQOLS estimator: provided the screening step is pure, the resulting interval attains nominal coverage both unconditionally and conditionally on the screening data. Hence the main site can gain efficiency by pooling information from compatible sites without the data-driven site selection compromising the validity of inference.  

\subsection{Final estimator of PTE}\label{combine}
With an appropriately chosen spline basis, the QOLS-based PTE provides a good approximation to the original PTE \citep{chen2007large}. To further improve estimation efficiency, %the federated estimation of $\PTE$, 
we combine the SIVW estimator, $\PTEhat_g^{I}$, and the SCQOLS estimator, $\PTEhat_b^{I}$, through a convex combination 
\begin{align*}
    \PTEhat_\eta &= \eta \PTEhat_g^{I} + (1-\eta) \PTEhat_b^{I},
\end{align*}
where the weight $\eta \in[0,1]$ is obtained by minimizing the variance of $\PTEhat_\eta$. With a bit of algebra, we obtain the closed form expression
\begin{align*}
   \eta=  \frac{\var[\PTEhat_b^{I}] -\cov[\PTEhat_g^{I},\PTEhat_b^{I}]}{\var[\PTEhat_g^{I}] + \var[\PTEhat_b^{I}] - 2\cov[\PTEhat_g^{I},\PTEhat_b^{I}]} ,
\end{align*}
which can be estimated by its empirical counterpart, denoted as $\etahat$. Denote $\PTEhat=\PTEhat_{\etahat}$ as the final estimator of $\PTE$ based on the estimated convex-combination weight $\etahat$. 

The convex combination has variance no larger than either component estimator. Under consistent estimation of the joint covariance matrix and combination weight, the estimated combination asymptotically inherits this property.

\section{Simulation study} \label{sec:sim}

We evaluated the finite-sample performance of the proposed federated learning methods through simulation studies. All simulation results were based on 500 Monte Carlo replications, with 500 bootstrap resamples used for standard error estimation.

We considered two data-generating processes (DGPs):
\[
\begin{aligned}
\text{DGP1:}\quad & S^{(0)}\sim\mathrm{Gamma}(2,1), \quad Y^{(0)}=I\{\mathrm{Exp}(1)/(0.17S^{(0)})>1\},\\
& S^{(1)}\sim\mathrm{Gamma}(6,0.5), \quad Y^{(1)}=I\{\mathrm{Exp}(1)/(0.1+0.2S^{(1)})>1\};\\[6pt]
\text{DGP2:}\quad & S^{(0)}\sim\mathrm{Gamma}(2,1), \quad Y^{(0)}=I\{\mathrm{Exp}(1)/(0.05S^{(0)})>1\},\\
& S^{(1)}\sim\mathrm{Gamma}(6,0.5), \quad Y^{(1)}=I\{\mathrm{Exp}(1)/(0.1+0.15S^{(1)})>1\}.
\end{aligned}
\]

The true PTE values under DGP1 and DGP2 are 0.694 and 0.464, respectively. We considered two simulation settings differing in the total number of sites. In Setting 1, 10 sites were generated, with five sites under each DGP. In Setting 2, 40 sites were generated, with 20 sites under each DGP. Under each DGP, we considered five site-level sample sizes (2000, 3000, 4000, 5000, and 6000), with one site per sample size in Setting 1 and four sites per sample size in Setting 2. At each site, half of the observations were randomly assigned to each treatment arm.

% {\color{red} $n_k$=400, 800, 1200, 1600, 2000; PTE=0.3, 0.5, 0.6, with three main sites from three PTE groups. So do 5$\times$3 sites and 5$\times$3$\times$10 sites.}
% {\color{red} use the new screening rule}

The data at each site were randomly divided into two equally sized samples for screening and inference. PTE estimates and relevant site-level summary statistics were calculated separately from each sample.
The inference sample was further randomly divided into two approximately equal-sized folds to implement cross-fitting for SIVW and the final convex-combination estimator. Cross-fitting was used to reduce potential finite-sample bias arising from the dependence between estimated weights and PTE estimates. For SIVW, we calculated the inverse-variance weights using bootstrap variance estimates from one fold and applied these weights to PTE estimates from the other fold. We then reversed the roles of the two folds and averaged the resulting estimates to obtain the cross-fitted SIVW estimator. A similar procedure was used for the final convex-combination estimator, with combination weights estimated from bootstrap variance and covariance estimates from one fold and applied to the corresponding component estimates from the other fold. Although the SIVW estimator uses information from both folds and thus some dependence may remain, the cross-fitting procedure was intended to reduce finite-sample dependence between estimated combination weights and component estimators. For site-specific QOLS estimation, we used a common natural cubic spline basis with four basis functions and no intercept. For each site, we calculated the 2.5th, 30th, 50th, 70th, and 97.5th percentiles of the surrogate distribution. The medians of the corresponding percentiles across all $K+1=10$ or $40$ sites were used to determine two boundary knots (2.5th and 97.5th percentiles) and three interior knots (30th, 50th, and 70th percentiles). The same lower and upper boundaries were used for nonparametric PTE estimation.

The screening procedure described in Section \ref{sec:screen} involves a tuning parameter, the threshold $\lambda_n$ in the screening weight (\ref{weight}). For each combined estimator, the SIVW estimator or the SCQOLS estimator, we selected the optimal threshold from a search grid $\Lambda$ using five-fold cross-validation on the main-site screening sample $\bD_0^S$. We used the same search grid \(\Lambda\) across all sample sizes to facilitate comparisons of screening performance.
Specifically, we randomly partitioned each site's screening sample $\bD_k^S$ into five approximately equal-sized folds, $\{\bD_{k,(m)}^S:m=1,\dots,5,\ k=0,\dots,K\}$. For each fold $m$, we obtained site-specific nonparametric and QOLS estimates, denoted by superscript $(-m)$, using the screening data excluding the $m$th fold, $\bD_{k,(-m)}^S=\bD_k^S\setminus\bD_{k,(m)}^S$. Let $\Ical_\lambda^{(-m)}\subseteq\{0,\dots,K\}$ denote the set of sites selected using these estimates with threshold $\lambda\in\Lambda$. Because our objective is to estimate the $\PTE$ for the main site rather than a common $\PTE$ across all sites, we evaluated the cross-validation loss on the held-out main-site screening fold $\bD_{0,(m)}^S$.
For SIVW, the loss function for the $m$th fold is
\[
\widehat{L}_g(m;\lambda)=2|\bD_{0,(m)}^S|^{-1}\sum_{(Y_i,S_i,A_i)\in\bD_{0,(m)}^S}[Y_i-\ghat^{(-m)}(S_i)]^2.
\]
Here, $\ghat^{(-m)}(\cdot)$ was obtained by inverse-variance weighting of the site-specific transformation estimates $\ghat_k^{(-m)}(\cdot)$, $k\in\Ical_\lambda^{(-m)}$, using the same weights as those in the corresponding SIVW estimator.
For SCQOLS, the loss function was evaluated using the estimated transformation coefficients $\bbetahat^{(-m)}$ and the nuisance moments calculated from the held-out main-site screening fold $\bD_{0,(m)}^S$:
\[
\widehat{L}_b(m;\lambda)=\sum_{a=0}^1[\nuhat_{a,Y}^{(m)}-2\bbetahat^{(-m)\top}\nuhat_{a,Y\Phi}^{(m)}+\bbetahat^{(-m)\top}\nuhat_{a,\Phi}^{(m)}\bbetahat^{(-m)}]
-2\prod_{a=0}^1[\muhat_a^{(m)}-\bbetahat^{(-m)\top}\muhat_{a,\Phi}^{(m)}].
\]
For each estimator, we selected the threshold that minimized the average cross-validation loss across the five folds, $\widehat{L}(\lambda)=5^{-1}\sum_{m=1}^5\widehat{L}(m;\lambda)$. Using the resulting optimal thresholds, $\lambda_g^*$ and $\lambda_b^*$, we repeated site screening using the entire screening samples to obtain the final selected sets $\Ical_{\lambda_g^*}$ and $\Ical_{\lambda_b^*}$ for the inference phase.

% {\color{red} We did split-sample inference after site screening, while dependence on the inference sample is omitted in the estimation results for simplicity.}
Using summary statistics from the inference samples of the selected sites, we evaluated the finite-sample performance of the three proposed federated estimators: the SIVW estimator $\PTEhat_g^{(c)}$, the SCQOLS estimator $\PTEhat_b^{(c)}$, and their convex-combination estimator $\PTEhat^{(c)}$. We also considered two sets of estimators for comparison: (1) the corresponding oracle estimators, $\PTEhat_g^{(o)}$, $\PTEhat_b^{(o)}$, and $\PTEhat^{(o)}$, assuming that the true compatible set $\Ical_0$ was known; and (2) the single-site nonparametric and QOLS-based PTE estimators and their convex-combination estimator, denoted by $\PTEhat_g^{(s)}$, $\PTEhat_b^{(s)}$, and $\PTEhat^{(s)}$, respectively, using all observations from the main site.

\begin{table}[H]
\centering
\resizebox{0.85\textwidth}{!}{%
\begin{tabular}{llc|cccc|cccc}
\multicolumn{3}{c}{~} & \multicolumn{4}{c}{Setting 1: $K+1=10$} & \multicolumn{4}{c}{Setting 2: $K+1=40$} \\
\hline
Main site & Est & True & Bias & ESE & ASE & CP & Bias & ESE & ASE & CP \\ \hline
& $\PTEhat_g^{(s)}$ & 0.694 & -0.002 & 0.050 & 0.050 & 0.94 & -0.002 & 0.050 & 0.050 & 0.94 \\         
& $\PTEhat_g^{(c)}$ & 0.694 & -0.004 & 0.046 & 0.037 & 0.92 & -0.003 & 0.045 & 0.037 & 0.92 \\         
\cline{2-11}
Site 1 & $\PTEhat_b^{(s)}$ & 0.694 & 0.005 & 0.051 & 0.052 & 0.95 & 0.005 & 0.051 & 0.052 & 0.95 \\ 
$n_1=2000$ & $\PTEhat_b^{(c)}$ & 0.694 & -0.001 & 0.045 & 0.033 & 0.90 & 0.002 & 0.046 & 0.037 & 0.93 \\ 
\cline{2-11}
~ & $\PTEhat^{(s)}$ & 0.694 & -0.002 & 0.050 & 0.050 & 0.94 & -0.002 & 0.050 & 0.050 & 0.94 \\         
~ & $\PTEhat^{(c)}$ & 0.694 & -0.004 & 0.039 & 0.029 & 0.91 & -0.002 & 0.041 & 0.031 & 0.94 \\         
\hline
& $\PTEhat_g^{(s)}$ & 0.694 & -0.003 & 0.043 & 0.041 & 0.94 & -0.003 & 0.043 & 0.041 & 0.94 \\          
& $\PTEhat_g^{(c)}$ & 0.694 & -0.004 & 0.035 & 0.033 & 0.94 & -0.005 & 0.035 & 0.030 & 0.94 \\         
\cline{2-11}
Site 2 & $\PTEhat_b^{(s)}$ & 0.694 & 0.003 & 0.043 & 0.042 & 0.95 & 0.003 & 0.043 & 0.042 & 0.95 \\ 
$n_2=3000$ & $\PTEhat_b^{(c)}$ & 0.694 & -0.002 & 0.035 & 0.030 & 0.94 & -0.001 & 0.036 & 0.031 & 0.94 \\ 
 \cline{2-11}
~ & $\PTEhat^{(s)}$ & 0.694 & -0.002 & 0.042 & 0.041 & 0.94 & -0.002 & 0.042 & 0.041 & 0.94 \\         
~ & $\PTEhat^{(c)}$ & 0.694 & -0.003 & 0.032 & 0.027 & 0.94 & -0.004 & 0.030 & 0.026 & 0.94 \\
 \hline
& $\PTEhat_g^{(s)}$ & 0.694 & -0.003 & 0.035 & 0.035 & 0.95 & -0.003 & 0.035 & 0.035 & 0.95 \\           
& $\PTEhat_g^{(c)}$ & 0.694 & -0.005 & 0.032 & 0.030 & 0.94 & -0.004 & 0.032 & 0.028 & 0.92 \\          
\cline{2-11}
Site 3 & $\PTEhat_b^{(s)}$ & 0.694 & 0.001 & 0.035 & 0.036 & 0.96 & 0.001 & 0.035 & 0.036 & 0.96 \\         
$n_3=4000$ & $\PTEhat_b^{(c)}$ & 0.694 & 0.001 & 0.034 & 0.030 & 0.92 & 0.001 & 0.034 & 0.028 & 0.92 \\ 
\cline{2-11}
~ & $\PTEhat^{(s)}$ & 0.694 & -0.003 & 0.034 & 0.035 & 0.95 & -0.003 & 0.034 & 0.035 & 0.95 \\         
~ & $\PTEhat^{(c)}$ & 0.694 & -0.002 & 0.029 & 0.027 & 0.94 & -0.001 & 0.028 & 0.024 & 0.93 \\         
\hline
& $\PTEhat_g^{(s)}$ & 0.694 & -0.004 & 0.032 & 0.031 & 0.92 & -0.004 & 0.032 & 0.031 & 0.92 \\          
& $\PTEhat_g^{(c)}$ & 0.694 & -0.006 & 0.029 & 0.028 & 0.94 & -0.005 & 0.027 & 0.026 & 0.95 \\         
\cline{2-11}
Site 4 & $\PTEhat_b^{(s)}$ & 0.694 & -0.001 & 0.033 & 0.032 & 0.93 & -0.001 & 0.033 & 0.032 & 0.93 \\          
$n_4=5000$ & $\PTEhat_b^{(c)}$ & 0.694 & -0.001 & 0.030 & 0.028 & 0.94 & 0.000 & 0.029 & 0.026 & 0.93 \\ 
\cline{2-11}
~ & $\PTEhat^{(s)}$ & 0.694 & -0.004 & 0.032 & 0.031 & 0.93 & -0.004 & 0.032 & 0.031 & 0.93 \\          
~ & $\PTEhat^{(c)}$ & 0.694 & -0.004 & 0.027 & 0.025 & 0.94 & -0.002 & 0.024 & 0.023 & 0.94 \\ 
 \hline
& $\PTEhat_g^{(s)}$ & 0.694 & -0.003 & 0.028 & 0.029 & 0.97 & -0.003 & 0.028 & 0.029 & 0.97 \\         
& $\PTEhat_g^{(c)}$ & 0.694 & -0.004 & {0.029} & 0.028 & 0.95 & -0.005 & 0.022 & 0.021 & 0.94 \\         
\cline{2-11}
Site 5 & $\PTEhat_b^{(s)}$ & 0.694 & 0.000 & 0.028 & 0.029 & 0.96 & 0.000 & 0.028 & 0.029 & 0.96 \\           
$n_5=6000$ & $\PTEhat_b^{(c)}$ & 0.694 & 0.000 & {0.028} & 0.027 & 0.94 & 0.000 & 0.022 & 0.021 & 0.94 \\         
\cline{2-11}
~ & $\PTEhat^{(s)}$ & 0.694 & -0.003 & 0.028 & 0.029 & 0.97 & -0.003 & 0.028 & 0.029 & 0.97 \\          
~ & $\PTEhat^{(c)}$ & 0.694 & -0.002 & 0.025 & 0.025 & 0.96 & -0.002 & 0.018 & 0.018 & 0.95 \\         
\hline
~ & $\PTEhat_g^{(o)}$ & 0.694 & -0.004 & 0.017 & 0.016 & 0.94 & -0.005 & 0.008 & 0.008 & 0.90 \\  
Oracle & $\PTEhat_b^{(o)}$ & 0.694 & 0.000 & 0.016 & 0.016 & 0.95 & -0.002 & 0.008 & 0.008 & 0.92 \\ 
~ & $\PTEhat^{(o)}$ & 0.694 & -0.001 & 0.016 & 0.016 & 0.94 & -0.002 & 0.008 & 0.008 & 0.92 \\   \hline
\end{tabular}}
\caption{\footnotesize Simulation results for Setting 1 (10 sites) and Setting 2 (40 sites), with each of Sites 1--5 serving in turn as the main site. The table reports the true $\PTE$ values, biases, empirical standard errors (ESEs), average bootstrap standard errors (ASEs), and empirical coverage probabilities (CPs) of nominal 95\% confidence intervals. The estimators include the nonparametric estimator $\PTEhat_g$, the QOLS-based estimator $\PTEhat_b$, and their convex-combination estimator $\PTEhat$. Superscripts $(s)$, $(c)$, and $(o)$ denote the single-site, screened federated, and oracle estimators, respectively.
 } \label{tab:S1}
\end{table}

\begin{table}[H]
\centering
\resizebox{0.85\textwidth}{!}{%
\begin{tabular}{llc|cccc|cccc}
\multicolumn{3}{c}{~} & \multicolumn{4}{c}{Setting 1: $K+1=10$} & \multicolumn{4}{c}{Setting 2: $K+1=40$} \\
\hline
Main site & Est & True & Bias & ESE & ASE & CP & Bias & ESE & ASE & CP \\ \hline
& $\PTEhat_g^{(s)}$ & 0.464 & 0.003 & 0.027 & 0.028 & 0.96 & 0.003 & 0.027 & 0.028 & 0.96 \\ 
& $\PTEhat_g^{(c)}$ & 0.464 & 0.008 & 0.022 & 0.020 & 0.93 & 0.006 & 0.025 & 0.020 & 0.92 \\ 
\cline{2-11}
Site 6 & $\PTEhat_b^{(s)}$ & 0.464 & 0.000 & 0.027 & 0.028 & 0.96 & 0.000 & 0.027 & 0.028 & 0.96 \\ 
$n_6=2000$ & $\PTEhat_b^{(c)}$ & 0.464 & 0.000 & 0.024 & 0.020 & 0.95 & -0.002 & 0.024 & 0.021 & 0.93 \\ 
         \cline{2-11}
~ & $\PTEhat^{(s)}$ & 0.464 & 0.001 & 0.027 & 0.027 & 0.95 & 0.001 & 0.027 & 0.027 & 0.95 \\ 
~ & $\PTEhat^{(c)}$ & 0.464 & 0.004 & 0.019 & 0.017 & 0.94 & 0.003 & 0.021 & 0.016 & 0.93 \\ 
\hline
& $\PTEhat_g^{(s)}$ & 0.464 & 0.001 & 0.021 & 0.023 & 0.97 & 0.001 & 0.021 & 0.023 & 0.97 \\ 
& $\PTEhat_g^{(c)}$ & 0.464 & 0.005 & 0.018 & 0.018 & 0.95 & 0.005 & 0.017 & 0.016 & 0.94 \\ 
\cline{2-11}
Site 7 & $\PTEhat_b^{(s)}$ & 0.464 & -0.002 & 0.021 & 0.023 & 0.96 & -0.002 & 0.021 & 0.023 & 0.96 \\ 
$n_7=3000$ & $\PTEhat_b^{(c)}$ & 0.464 & 0.000 & 0.019 & 0.018 & 0.95 & -0.002 & 0.017 & 0.016 & 0.96 \\ 
\cline{2-11}
~ & $\PTEhat^{(s)}$ & 0.464 & -0.001 & 0.021 & 0.022 & 0.96 & -0.001 & 0.021 & 0.022 & 0.96 \\ 
~ & $\PTEhat^{(c)}$ & 0.464 & 0.003 & 0.016 & 0.015 & 0.94 & 0.002 & 0.014 & 0.013 & 0.95 \\ 
\hline
& $\PTEhat_g^{(s)}$ & 0.464 & 0.002 & 0.020 & 0.020 & 0.94 & 0.002 & 0.020 & 0.020 & 0.94 \\ 
& $\PTEhat_g^{(c)}$ & 0.464 & 0.005 & 0.018 & 0.017 & 0.93 & 0.005 & 0.018 & 0.016 & 0.93 \\ 
\cline{2-11}
Site 8 & $\PTEhat_b^{(s)}$ & 0.464 & -0.001 & 0.020 & 0.020 & 0.94 & -0.001 & 0.020 & 0.020 & 0.94 \\ 
$n_8=4000$ & $\PTEhat_b^{(c)}$ & 0.464 & -0.001 & 0.018 & 0.017 & 0.96 & 0.000 & 0.018 & 0.016 & 0.96 \\ 
\cline{2-11}
~ & $\PTEhat^{(s)}$ & 0.464 & 0.000 & 0.020 & 0.019 & 0.94 & 0.000 & 0.020 & 0.019 & 0.94 \\ 
~ & $\PTEhat^{(c)}$ & 0.464 & 0.002 & 0.016 & 0.015 & 0.94 & 0.003 & 0.016 & 0.013 & 0.94 \\ 
\hline
& $\PTEhat_g^{(s)}$ & 0.464 & 0.001 & 0.017 & 0.018 & 0.96 & 0.001 & 0.017 & 0.018 & 0.96 \\ 
& $\PTEhat_g^{(c)}$ & 0.464 & 0.005 & {0.017} & 0.016 & 0.93 & 0.005 & 0.013 & 0.013 & 0.93 \\ 
\cline{2-11}
Site 9 & $\PTEhat_b^{(s)}$ & 0.464 & -0.002 & 0.017 & 0.017 & 0.95 & -0.002 & 0.017 & 0.017 & 0.95 \\ 
$n_9=5000$ & $\PTEhat_b^{(c)}$ & 0.464 & -0.001 & {0.017} & 0.016 & 0.94 & -0.001 & 0.015 & 0.012 & 0.93 \\ 
\cline{2-11}
~ & $\PTEhat^{(s)}$ & 0.464 & -0.001 & 0.017 & 0.017 & 0.96 & -0.001 & 0.017 & 0.017 & 0.96 \\ 
~ & $\PTEhat^{(c)}$ & 0.464 & 0.002 & 0.015 & 0.014 & 0.93 & 0.002 & 0.011 & 0.010 & 0.93 \\ 
\hline
& $\PTEhat_g^{(s)}$ & 0.464 & 0.000 & 0.016 & 0.016 & 0.96 & 0.000 & 0.016 & 0.016 & 0.96 \\         
& $\PTEhat_g^{(c)}$ & 0.464 & 0.004 & {0.016} & 0.016 & 0.94 & 0.004 & 0.012 & 0.012 & 0.93 \\ 
\cline{2-11}
Site 10 & $\PTEhat_b^{(s)}$ & 0.464 & -0.002 & 0.016 & 0.016 & 0.95 & -0.002 & 0.016 & 0.016 & 0.95 \\         
$n_{10}=6000$ & $\PTEhat_b^{(c)}$ & 0.464 & -0.001 & {0.016} & 0.016 & 0.96 & -0.002 & 0.013 & 0.012 & 0.96 \\   
\cline{2-11}
~ & $\PTEhat^{(s)}$ & 0.464 & -0.001 & 0.016 & 0.016 & 0.95 & -0.001 & 0.016 & 0.016 & 0.95 \\         
~ & $\PTEhat^{(c)}$ & 0.464 & 0.002 & 0.014 & 0.014 & 0.95 & 0.001 & 0.010 & 0.009 & 0.96 \\         
\hline
~ & $\PTEhat_g^{(o)}$ & 0.464 & 0.002 & 0.008 & 0.010 & 0.96 & 0.002 & 0.004 & 0.006 & 0.98 \\ 
Oracle & $\PTEhat_b^{(o)}$ & 0.464 & -0.002 & 0.008 & 0.009 & 0.96 & -0.002 & 0.004 & 0.004 & 0.93 \\ 
& $\PTEhat^{(o)}$ & 0.464 & -0.001 & 0.008 & 0.009 & 0.95 & -0.002 & 0.004 & 0.004 & 0.93 \\ 
\hline
\end{tabular}}
\caption{\footnotesize Simulation results for Setting 1 (10 sites) and Setting 2 (40 sites), with each of Sites 6--10 serving in turn as the main site. The table reports the true $\PTE$ values, biases, empirical standard errors (ESEs), average bootstrap standard errors (ASEs), and empirical coverage probabilities (CPs) of nominal 95\% confidence intervals. The estimators include the nonparametric estimator $\PTEhat_g$, the QOLS-based estimator $\PTEhat_b$, and their convex-combination estimator $\PTEhat$. Superscripts $(s)$, $(c)$, and $(o)$ denote the single-site, screened federated, and oracle estimators, respectively.
% Simulation results of Setting 1 and Setting 2 with main site at Site 6 - 10, respectively. True values, biases, empirical standard errors (ESE), average of estimated standard errors (ASE) and 95\% coverage probabilities (CP) are reported. Displayed estimators are the proposed Screened Inverse Variance Weighted $\PTEhat_g$, Screened Combined Quasi-OLS estimator $\PTEhat_b$, and convex combined estimator $\PTEhat$, where superscript $(s)$ denotes estimates using the single main site data only; $(c)$ denotes the proposed estimate combining across sites; and $(o)$ denotes the oracle estimators.   
 } \label{tab:S2}
\end{table}

%\clearpage

Simulation results are summarized in Table \ref{tab:S1} and Table \ref{tab:S2}. Across both settings, the proposed estimators exhibited small biases. The bootstrap standard errors were generally close to the empirical standard errors, with CPs close to the nominal 95\% level. We have more observations as follows. First, in Setting 1, both SIVW and SCQOLS selected, on average, more than three sites from the five-site compatible set. In Setting 2, both methods selected more compatible sites, generally leading to greater estimation efficiency. Neither method selected any incompatible sites in any simulation replication. Second, both SIVW and SCQOLS generally achieved greater efficiency than their corresponding single-site estimators, though they remained less efficient than the oracle estimators.
Note that the single-site estimators used all observations from the main site, whereas the federated estimators used only the inference samples for estimation. Therefore, the additional information borrowed from compatible external sites must offset the information loss due to sample splitting to achieve an efficiency gain. In Setting 1, the efficiency gains were limited for Sites 5 and 10, which had the largest sample sizes, because more information from external sites was needed to offset the information loss due to sample splitting. Third, the convex-combination estimator generally achieved greater or comparable efficiency relative to its two component estimators in the screened, oracle, and single-site analyses.

\section{Real data analysis} \label{sec:app}
% {\color{red} Need to redo this section similarly to the simulation section.}

Our proposed federated $\PTE$ estimation framework for heterogeneous clinical studies was motivated by randomized clinical trials from the Chronic Kidney Disease Epidemiology Collaboration (CKD-EPI), a leading research consortium focused on the measurement and estimation of glomerular filtration rate (GFR) and the evaluation of surrogate endpoints in clinical trials involving chronic kidney disease (CKD)\footnote{\href{https://www.tuftsmedicine.org/research-clinical-trials/research-institutes-research-specialty/chronic-kidney-disease-epidemiology-collaboration-ckd-epi}{https://www.tuftsmedicine.org/research-clinical-trials/research-institutes-research-specialty/chronic-kidney-disease-epidemiology-collaboration-ckd-epi}}. 
Kidney disease is a global public health concern and recent studies have suggested using GFR decline as a surrogate biomarker for traditional clinical endpoints of CKD progression, such as kidney failure and doubling of serum creatinine, to accelerate the evaluation of therapeutic efficacy and drug development \citep{grams2019gfr, inker2019gfr, inker2023gfr}. 
Here, we illustrate the proposed methods by evaluating the effectiveness of the 18-month GFR slope (S) as a surrogate for the 24-month GFR slope (Y). 

We applied the proposed methods to 21 studies from the CKD-EPI consortium, comprising a total of 76,475 participants. 
% The main RCT of interest was the AASK trial \citep{Wright2002AASK} (site ID: 6), which was a multicenter, randomized, double-blind, controlled clinical trial designed to investigate the effects of renin-angiotensin system blocker (RASB) and dihydropyridine calcium channel blocker (CCB) on CKD progression in Black adults with hypertensive nephrosclerosis from February 1995 to September 1998.
% This main site included 557 subjects for analysis, with 181 assigned to the treatment group.
% 62	HALT-PKD A (BP)	CKD	Low v Usual BP
The main RCT of interest was the HALT-PKD Study A trial (\citealp{Schrier2014}; site ID: 4),  a randomized, double-blind, placebo-controlled clinical trial that enrolled participants from February 2006 to June 2009 to investigate the effects of blood pressure control on CKD progression in patients with early-stage autosomal dominant polycystic kidney disease. The analysis included 488 participants from the main site, with 247 assigned to the treatment group.

Site-specific $\PTE$ estimates and nuisance statistics were calculated for each trial using the short-term GFR slope as $S$ and the long-term slope as $Y$, with standard errors estimated using 500 bootstrap resamples. The median site-specific $\PTE$ estimates were 0.636 for the nonparametric approach and 0.629 for the QOLS-based approach. Detailed site-level estimates are provided in Appendix \ref{realsupp}. 

Following the notation introduced earlier, we omit the inference sample superscript for simplicity.
The subscripts $g$ and $b$ denote the nonparametric and  QOLS-based estimators, respectively.  The final convex-combination estimator, $\PTEhat$, combines the proposed SIVW estimator, $\PTEhat_g$, and SCQOLS estimator, $\PTEhat_b$. 
For the proposed screened estimators, denoted by the superscript $(c)$, the screening threshold $\lambda_n$ was adaptively selected from the search grid $\{0.1,0.2,\dots,1\}$  using the cross-validation procedure described in Section \ref{sec:sim}.  The corresponding single-site  estimators are denoted by the superscript $(s)$.

Table \ref{tab:realdata} presents the estimation results while detailed screening results are provided in Appendix \ref{realsupp}.
The adaptive screening procedure selected 2 sites for SIVW and 7 sites for SCQOLS from the 20 candidate trials.
% \textcolor{magenta}{From LP: Hmm I didn't think about this possibility before now - are you suggesting that people do this in general, that is, if each method selects a different subset, then they should take the intersection? Is that what you did in the simulations also? Does that mess up the theory then if possibly your resulting intersection is not the right set, or maybe is even empty?}
% We adopted a conservative approach to use the intersection of recommended sites as the selected set, which includes eight candidate trials (ID: 6, 19, 31, 32, 36, 37, 38, 46) as well as the main site (ID: 39). 
% Then we reran the combined estimation procedure with the selected unbiased set and provided point estimates, standard errors and confidence intervals in Table \ref{tab:realdata}.
Both SIVW and SCQOLS yielded substantially smaller standard errors than their corresponding single-site estimators, with relative efficiencies of 2.78 and 8.86, respectively. The 95\% confidence intervals of the proposed federated estimators were contained within those of the corresponding single-site estimators.

The final convex-combination estimator yielded a narrower confidence interval than SIVW and SCQOLS.
Although no universally accepted threshold for $\PTE$ has been established, it is commonly suggested that a surrogate be valid when the lower bound of its confidence interval exceeds a prespecified threshold 0.50 \citep{lin1997estimating}. 
Under this criterion, the 18-month GFR slope is considered a good surrogate based on the proposed federated convex-combination estimator, with a lower confidence bound of 0.556 exceeding the threshold of 0.5.
This finding illustrates the potential practical value of borrowing information across sites or trials: improved efficiency can strengthen statistical evidence regarding the value of a surrogate biomarker.

\begin{table}[H]
\centering
\begin{tabular}{ccccc}
\hline
& Estimator & Est & SE & 95\% CI  \\ 
\hline
% \multirow{2}{*}{SIVW} & $\PTE_g^{(s)}$ & 0.604 & 0.120 & (0.369, 0.839) \\
% & $\PTE_g^{(c)}$ & 0.621 & 0.053 & (0.516, 0.726) \\ \hline
% \multirow{2}{*}{SCQOLS} & $\PTE_b^{(s)}$ & 0.629 & 0.132 & (0.371, 0.887) \\
% & $\PTE_b^{(c)}$ & 0.633 & 0.072 & (0.492, 0.774) \\ \hline
% \multirow{2}{*}{Final} & $\PTE^{(s)}$ & 0.604 & 0.120 & (0.369, 0.839) \\
% & $\PTE^{(c)}$ & 0.617 & 0.054 & (0.512, 0.722) \\
% \hline
\multirow{2}{*}{Nonparametric} & $\PTE_g^{(s)}$ & 0.604 & 0.120 & (0.369, 0.839) \\
& $\PTE_g^{(c)}$ & 0.603 & 0.072 & (0.463, 0.744) \\\hline
\multirow{2}{*}{QOLS} & $\PTE_b^{(s)}$ & 0.629 & 0.132 & (0.371, 0.887) \\
& $\PTE_b^{(c)}$ & 0.642 & 0.044 & (0.555, 0.729) \\\hline
\multirow{2}{*}{Convex combination} & $\PTE^{(s)}$ & 0.604 & 0.120 & (0.369, 0.839) \\
& $\PTE^{(c)}$ & 0.634 & 0.040 & (0.556, 0.711) \\
\hline
\end{tabular}
\caption{$\PTE$ estimation results for the CKD-EPI data.
The table reports point estimates (Est), estimated standard errors (SEs), and 95\% confidence intervals (CIs) for the nonparametric and QOLS-based estimators and their convex combination. Superscripts $(s)$ and $(c)$ denote single-site and screened federated estimators, respectively.
%Set ALLRX = 60 as the main site ($n=241, n_1=121, n_0=120$).
} \label{tab:realdata}
\end{table}

\section{Discussion}\label{discuss}
More efficient surrogate evaluation has the potential to accelerate the identification of valid surrogate markers, enabling shorter, more cost-effective RCTs and faster delivery of effective treatments to patients. To support this goal, we have developed a one-shot federated learning framework that selectively integrates summary-level information from multiple clinical trials to improve surrogate evaluation in a specific trial of interest without sharing individual-level data. A key feature of our framework is the separation of site screening and subsequent estimation through sample splitting, which facilitates valid statistical inference while accommodating heterogeneity across trials. Importantly, valid inference does not require the identification of all compatible trials, allowing for flexible information borrowing to improve estimation efficiency.

Our methodological contributions include two estimators for federated PTE estimation: (1) the Screened Inverse Variance Weighted (SIVW) estimator, which combines site-specific nonparametric PTE estimates based on the optimal surrogate transformation of \citet{wang2020model}; and (2) the Screened Combined Quasi-OLS (SCQOLS) estimator, which approximates the optimal transformation using a spline basis and integrates summary statistics from selected sites to estimate the corresponding PTE. To further improve estimation efficiency, we developed a convex combination of these two estimators, achieving efficiency at least as high as that of either component estimator. Simulation studies demonstrated that the proposed federated estimators generally improved estimation efficiency relative to their single-site counterparts while maintaining small biases and satisfactory confidence interval coverage.

Most existing surrogate evaluation methods that combine information across multiple studies focus on meta-analysis of surrogate effects across trials rather than improving inference for a primary study of interest \citep{buyse2000validation,daniels1997meta,gail2000meta}. Additionally, these methods typically assume parametric distributional models (e.g., multivariate normality) and may require access to individual-level data from all studies, which is often infeasible due to data privacy concerns, data harmonization challenges, or institutional data-sharing restrictions. Our federated approach addresses these challenges by selectively integrating summary-level statistics from external studies to improve estimation efficiency for the primary study. By avoiding the sharing of individual-level data, our approach reduces privacy risks and facilitates compliance with modern data governance and privacy regulations (e.g., HIPAA, GDPR) \citep{shafik2026regulatory,brauneck2023federated,loftus2022federated}. These features make our framework particularly attractive for research networks and data collaboratives where individual-level data sharing is restricted.  

An important consideration in the proposed sample-splitting framework is the trade-off between inferential validity and estimation efficiency. Although the SIVW estimator is asymptotically at least as efficient as the single-site estimator based on the inference sample alone, it is not necessarily more efficient than the single-site estimator based on the entire main-site sample. The efficiency gain depends on whether the additional information borrowed from compatible external sites offsets the information loss due to sample splitting. In settings with many candidate trials, as illustrated in our motivating example and simulation studies, there are substantial opportunities to improve estimation efficiency by borrowing information from compatible trials. In practice, allocating a smaller proportion of observations to screening may further reduce the efficiency loss due to sample splitting, provided that the screening sample sizes remain sufficiently large to reliably exclude incompatible sites. Determining the optimal allocation between screening and inference samples warrants further investigation.

In some clinical settings, multiple candidate surrogate markers exist for a single outcome (e.g., multiple biomarkers, imaging measures, or composite endpoints). A natural extension of our work is to identify the 
optimal combination or weighting of multiple surrogates to maximize surrogacy while maintaining interpretability \citep{wang2022fusion,parast2021evaluating}. Future research could develop federated methods to estimate the optimal linear or nonlinear combination of surrogates across studies, enabling data-driven selection of the  most informative surrogate panel. This would require extending our screening and integration 
framework to high-dimensional surrogate spaces, potentially using sparse PCA or supervised 
dimension reduction techniques adapted to the federated setting.

The proposed methods use 
screening to mitigate cross-study heterogeneity before data integration. In practice, observed 
cohort differences may be attributed to patient-level characteristics (e.g., age, disease 
severity, comorbidities). Surrogacy measures may exhibit greater consistency across trials within specific patient subgroups than across overall trial populations. Future extensions could develop 
adaptive federated methods that estimate subgroup-specific optimal surrogate transformations and 
PTE measures, allowing practitioners to identify for whom a surrogate is valid and facilitating precision surrogate evaluation across heterogeneous populations.

The proposed federated learning framework for surrogate evaluation can potentially be extended to settings in which the primary outcome is a censored time-to-event outcome, as well as to settings in which both the primary outcome and the surrogate are subject to censoring. Such extensions can be achieved by incorporating censoring-adjusted surrogate measure estimators developed for single-site studies \citep{wang2021quantifying,wang2025model}.

\section*{Acknowledgments}
This research was supported by the U.S. National Institutes of Health (NIH) under grant R01DK147734. The content is solely the responsibility of the authors and does not necessarily represent the official views of the NIH.

\bibliographystyle{apalike}
\bibliography{ref_LP}

@article{chen2007large,
  title={Large sample sieve estimation of semi-nonparametric models},
  author={Chen, Xiaohong},
  journal={Handbook of econometrics},
  volume={6},
  pages={5549--5632},
  year={2007},
  publisher={Elsevier}
}

@article{lin1997estimating,
  title={Estimating the proportion of treatment effect explained by a surrogate marker},
  author={Lin, DY and Fleming, TR and De Gruttola, V},
  journal={Statistics in medicine},
  volume={16},
  number={13},
  pages={1515--1527},
  year={1997},
  publisher={Wiley Online Library}
}

@article{wang2021quantifying,
  title={Quantifying the feasibility of shortening clinical trial duration using surrogate markers},
  author={Wang, Xuan and Cai, Tianxi and Tian, Lu and Bourgeois, Florence and Parast, Layla},
  journal={Statistics in medicine},
  volume={40},
  number={28},
  pages={6321--6343},
  year={2021},
  publisher={Wiley Online Library}
}

@article{wang2025model,
  title={Model-Free Approach to Evaluate a Censored Intermediate Outcome as a Surrogate for Overall Survival},
  author={Wang, Xuan and Cai, Tianxi and Tian, Lu and Parast, Layla},
  journal={Statistics in medicine},
  volume={44},
  number={20-22},
  pages={e70268},
  year={2025},
  publisher={Wiley Online Library}
}

@article{daniels1997meta,
  title={Meta-analysis for the evaluation of potential surrogate markers},
  author={Daniels, Michael J and Hughes, Michael D},
  journal={Statistics in medicine},
  volume={16},
  number={17},
  pages={1965--1982},
  year={1997},
  publisher={Wiley Online Library}
}

@article{gail2000meta,
  title={On meta-analytic assessment of surrogate outcomes},
  author={Gail, Mitchell H and Pfeiffer, Ruth and Van Houwelingen, Hans C and Carroll, Raymond J},
  journal={Biostatistics},
  volume={1},
  number={3},
  pages={231--246},
  year={2000},
  publisher={Oxford University Press}
}

@article{guo2025robust,
  title={Robust inference for federated meta-learning},
  author={Guo, Zijian and Li, Xiudi and Han, Larry and Cai, Tianxi},
  journal={Journal of the American Statistical Association},
  volume={120},
  number={551},
  pages={1695--1710},
  year={2025},
  publisher={Taylor \& Francis}
}

@article{zhou2024dtr,
  title = {Federated Offline Reinforcement Learning},
  volume = {119},
  ISSN = {1537-274X},
  url = {http://dx.doi.org/10.1080/01621459.2024.2310287},
  DOI = {10.1080/01621459.2024.2310287},
  number = {548},
  journal = {Journal of the American Statistical Association},
  publisher = {Informa UK Limited},
  author = {Zhou,  Doudou and Zhang,  Yufeng and Sonabend-W,  Aaron and Wang,  Zhaoran and Lu,  Junwei and Cai,  Tianxi},
  year = {2024},
  month = apr,
  pages = {3152–3163}
}

@article{guan2024image,
  title = {Federated learning for medical image analysis: A survey},
  volume = {151},
  ISSN = {0031-3203},
  url = {http://dx.doi.org/10.1016/j.patcog.2024.110424},
  DOI = {10.1016/j.patcog.2024.110424},
  journal = {Pattern Recognition},
  publisher = {Elsevier BV},
  author = {Guan,  Hao and Yap,  Pew-Thian and Bozoki,  Andrea and Liu,  Mingxia},
  year = {2024},
  month = jul,
  pages = {110424}
}

@article{lin2010relative,
  title={On the relative efficiency of using summary statistics versus individual-level data in meta-analysis},
  author={Lin, Dan-Yu and Zeng, Daniel},
  journal={Biometrika},
  volume={97},
  number={2},
  pages={321--332},
  year={2010},
  publisher={Oxford University Press}
}

@article{shen2020fusion,
  title={{iFusion}: Individualized fusion learning},
  author={Shen, Jieli and Liu, Regina Y and Xie, {Min-ge}},
  journal={Journal of the American Statistical Association},
  volume={115},
  number={531},
  pages={1251--1267},
  year={2020},
  publisher={Taylor \& Francis}
}

@article{jordan2018distributed,
  title = {Communication-Efficient Distributed Statistical Inference},
  volume = {114},
  ISSN = {1537-274X},
  url = {http://dx.doi.org/10.1080/01621459.2018.1429274},
  DOI = {10.1080/01621459.2018.1429274},
  number = {526},
  journal = {Journal of the American Statistical Association},
  publisher = {Informa UK Limited},
  author = {Jordan,  Michael I. and Lee,  Jason D. and Yang,  Yun},
  year = {2018},
  month = nov,
  pages = {668–681}
}

@article{duan2022distributed,
  title = {Heterogeneity-aware and communication-efficient distributed statistical inference},
  volume = {109},
  ISSN = {1464-3510},
  url = {http://dx.doi.org/10.1093/biomet/asab007},
  DOI = {10.1093/biomet/asab007},
  number = {1},
  journal = {Biometrika},
  publisher = {Oxford University Press (OUP)},
  author = {Duan,  Rui and Ning,  Yang and Chen,  Yong},
  year = {2022},
  month = mar,
  pages = {67–83}
}

@article{zhang2013distributed,
author = {Zhang, Yuchen and Duchi, John C. and Wainwright, Martin J.},
title = {Communication-efficient algorithms for statistical optimization},
year = {2013},
issue_date = {January 2013},
publisher = {JMLR.org},
volume = {14},
number = {1},
issn = {1532-4435},
journal = {Journal of Machine Learning Research},
month = jan,
pages = {3321–3363},
numpages = {43}
}

@article{wang2020model,
	Author = {Wang, Xuan and Parast, Layla and Tian, Lu and Cai, Tianxi},
	Journal = {Biometrika},
	Number = {1},
	Pages = {107--122},
	Publisher = {Oxford University Press},
	Title = {Model-free approach to quantifying the proportion of treatment effect explained by a surrogate marker},
	Volume = {107},
	Year = {2020}}

@article{wang2022fusion,
  title = {Robust Approach to Combining Multiple Markers to Improve Surrogacy},
  volume = {79},
  ISSN = {1541-0420},
  url = {http://dx.doi.org/10.1111/biom.13677},
  DOI = {10.1111/biom.13677},
  number = {2},
  journal = {Biometrics},
  publisher = {Oxford University Press (OUP)},
  author = {Wang,  Xuan and Parast,  Layla and Han,  Larry and Tian,  Lu and Cai,  Tianxi},
  year = {2022},
  month = apr,
  pages = {788–798}
}

@article{loftus2022federated,
  title={Federated learning for preserving data privacy in collaborative healthcare research},
  author={Loftus, Tyler J and Ruppert, Matthew M and Shickel, Benjamin and others},
  journal={Digital Health},
  volume={8},
  pages={20552076221134455},
  year={2022},
  publisher={SAGE Publications Sage UK: London, England}
}

@article{brauneck2023federated,
  title={Federated machine learning, privacy-enhancing technologies, and data protection laws in medical research: scoping review},
  author={Brauneck, Alissa and Schmalhorst, Louisa and Kazemi Majdabadi, Mohammad Mahdi and others},
  journal={Journal of medical Internet research},
  volume={25},
  pages={e41588},
  year={2023},
  publisher={JMIR Publications Toronto, Canada}
}

@article{shafik2026regulatory,
  title={Regulatory Frameworks: HIPAA, GDPR, and Compliance in Federated Learning},
  author={Shafik, Wasswa and Abubakari, Mussa Saidi},
  journal={The Convergence of Federated Learning and Healthcare 5.0 and Beyond: A New Era of Intelligent Health Systems},
  pages={99},
  year={2026},
  publisher={Springer}
}

@article{parast2021evaluating,
  title={Evaluating multiple surrogate markers with censored data},
  author={Parast, Layla and Cai, Tianxi and Tian, Lu},
  journal={Biometrics},
  volume={77},
  number={4},
  pages={1315--1327},
  year={2021},
  publisher={Oxford University Press}
}

@article{buyse2000validation,
	Author = {Buyse, Marc and Molenberghs, Geert and Burzykowski, Tomasz and Renard, Didier and Geys, Helena},
	Journal = {Biostatistics},
	Number = {1},
	Pages = {49--67},
	Publisher = {Oxford University Press},
	Title = {The validation of surrogate endpoints in meta-analyses of randomized experiments},
	Volume = {1},
	Year = {2000}}

@article{parast2016,
	Author = {Parast, Layla and McDermott, Mary M and Tian, Lu},
	Doi = {10.1002/sim.6820},
	Journal = {Statistics in {M}edicine},
	Number = {10},
	Pages = {1637-1653},
	Title = {Robust estimation of the proportion of treatment effect explained by surrogate marker information},
	Volume = {35},
	Year = {2016}}

@article{freedman1992sample,
	Author = {Freedman, Laurence S and Schatzkin, Arthur},
	Journal = {American Journal of Epidemiology},
	Number = {9},
	Pages = {1148--1159},
	Publisher = {Oxford Univ Press},
	Title = {Sample size for studying intermediate endpoints within intervention trials or observational studies},
	Volume = {136},
	Year = {1992}}

@article{wang2002measure,
	Author = {Wang, Yue and Taylor, Jeremy MG},
	Doi = {10.1111/j.0006-341X.2002.00803.x},
	Journal = {Biometrics},
	Number = {4},
	Pages = {803--812},
	Publisher = {Wiley Online Library},
	Title = {A measure of the proportion of treatment effect explained by a surrogate marker},
	Volume = {58},
	Year = {2002}}

@article{prentice1989surrogate,
	Author = {Prentice, Ross L},
	Doi = {10.1002/sim.4780080407},
	Journal = {Statistics in {M}edicine},
	Number = {4},
	Pages = {431--440},
	Publisher = {Wiley Online Library},
	Title = {Surrogate endpoints in clinical trials: definition and operational criteria},
	Volume = {8},
	Year = {1989}}

@ARTICLE{Li2020federated,
  author={Li, Tian and Sahu, Anit Kumar and Talwalkar, Ameet and Smith, Virginia},
  journal={IEEE Signal Processing Magazine}, 
  title={Federated Learning: Challenges, Methods, and Future Directions}, 
  year={2020},
  volume={37},
  number={3},
  pages={50-60},
  doi={10.1109/MSP.2020.2975749}}

@InProceedings{mcmahan2017federated,
  title = 	 {{Communication-efficient learning of deep networks from decentralized data}},
  author = 	 {McMahan, Brendan and Moore, Eider and Ramage, Daniel and others},
  booktitle = 	 {Proceedings of the 20th International Conference on Artificial Intelligence and Statistics},
  pages = 	 {1273--1282},
  year = 	 {2017},
  editor = 	 {Singh, Aarti and Zhu, Jerry},
  volume = 	 {54},
  series = 	 {Proceedings of Machine Learning Research},
  month = 	 {20--22 Apr},
  publisher =    {PMLR}
}

@article{liu2021fusion,
  title = {Nonparametric Fusion Learning for Multiparameters: Synthesize Inferences From Diverse Sources Using Data Depth and Confidence Distribution},
  volume = {117},
  ISSN = {1537-274X},
  url = {http://dx.doi.org/10.1080/01621459.2021.1902817},
  DOI = {10.1080/01621459.2021.1902817},
  number = {540},
  journal = {Journal of the American Statistical Association},
  publisher = {Informa UK Limited},
  author = {Liu,  Dungang and Liu,  Regina Y. and Xie,  {Min-ge}},
  year = {2021},
  month = apr,
  pages = {2086–2104}
}

@article{wang2023fusion,
  title = {A robust fusion-extraction procedure with summary statistics in the presence of biased sources},
  volume = {110},
  ISSN = {1464-3510},
  url = {http://dx.doi.org/10.1093/biomet/asad013},
  DOI = {10.1093/biomet/asad013},
  number = {4},
  journal = {Biometrika},
  publisher = {Oxford University Press (OUP)},
  author = {Wang,  Ruoyu and Wang,  Qihua and Miao,  Wang},
  year = {2023},
  month = mar,
  pages = {1023–1040}
}

@article{Zhang2015distributed,
author = {Zhang, Yuchen and Duchi, John and Wainwright, Martin},
title = {Divide and conquer kernel ridge regression: a distributed algorithm with minimax optimal rates},
year = {2015},
issue_date = {January 2015},
publisher = {JMLR.org},
volume = {16},
number = {1},
issn = {1532-4435},
DOI = {10.5555/2789272.2912104},
journal = {J. Mach. Learn. Res.},
month = jan,
pages = {3299–3340},
numpages = {42}
}

@article{chen2021distributedpca,
  title = {Distributed Estimation for Principal Component Analysis: An Enlarged Eigenspace Analysis},
  volume = {117},
  ISSN = {1537-274X},
  url = {http://dx.doi.org/10.1080/01621459.2021.1886937},
  DOI = {10.1080/01621459.2021.1886937},
  number = {540},
  journal = {Journal of the American Statistical Association},
  publisher = {Informa UK Limited},
  author = {Chen,  Xi and Lee,  Jason D. and Li,  He and Yang,  Yun},
  year = {2021},
  month = apr,
  pages = {1775–1786}
}

@misc{FDAlist,
  author = {{U.S. Food and Drug Administration}},
  title = {Table of Surrogate Endpoints That Were the Basis of Drug Approval or Licensure},
  url = {https://www.fda.gov/drugs/development-resources/table-surrogate-endpoints-were-basis-drug-approval-or-licensure},
  year = {2025}
}

@article{chen2014distributed,
  title = {A split-and-conquer approach for analysis of extraordinary large data},
  ISSN = {1017-0405},
  url = {http://dx.doi.org/10.5705/ss.2013.088},
  DOI = {10.5705/ss.2013.088},
  journal = {Statistica Sinica},
  publisher = {Statistica Sinica (Institute of Statistical Science)},
  author = {Chen,  Xueying and Xie,  {Min-ge}},
  year = {2014}
}

@article{malin2013,
  title = {Biomedical data privacy: problems,  perspectives,  and recent advances},
  volume = {20},
  ISSN = {1527-974X},
  url = {http://dx.doi.org/10.1136/amiajnl-2012-001509},
  DOI = {10.1136/amiajnl-2012-001509},
  number = {1},
  journal = {Journal of the American Medical Informatics Association},
  publisher = {Oxford University Press (OUP)},
  author = {Malin,  B. A. and Emam,  K. E. and O’Keefe,  C. M.},
  year = {2013},
  month = jan,
  pages = {2–6}
}

@article{dayan2021,
  title = {Federated learning for predicting clinical outcomes in patients with {COVID}-19},
  volume = {27},
  ISSN = {1546-170X},
  url = {http://dx.doi.org/10.1038/s41591-021-01506-3},
  DOI = {10.1038/s41591-021-01506-3},
  number = {10},
  journal = {Nature Medicine},
  publisher = {Springer Science and Business Media LLC},
  author = {Dayan,  Ittai and Roth,  Holger R. and Zhong,  Aoxiao and others},
  year = {2021},
  month = sep,
  pages = {1735–1743}
}

@article{grams2019gfr,
  title = {Evaluating Glomerular Filtration Rate Slope as a Surrogate End Point for {ESKD} in Clinical Trials: An Individual Participant Meta-Analysis of Observational Data},
  volume = {30},
  ISSN = {1533-3450},
  url = {http://dx.doi.org/10.1681/ASN.2019010008},
  DOI = {10.1681/asn.2019010008},
  number = {9},
  journal = {Journal of the American Society of Nephrology},
  publisher = {Ovid Technologies (Wolters Kluwer Health)},
  author = {Grams,  Morgan E. and Sang,  Yingying and Ballew,  Shoshana H. and others},
  year = {2019},
  month = jul,
  pages = {1746–1755}
}

@article{inker2019gfr,
  title = {{GFR} Slope as a Surrogate End Point for Kidney Disease Progression in Clinical Trials: A Meta-Analysis of Treatment Effects of Randomized Controlled Trials},
  volume = {30},
  ISSN = {1533-3450},
  url = {http://dx.doi.org/10.1681/ASN.2019010007},
  DOI = {10.1681/asn.2019010007},
  number = {9},
  journal = {Journal of the American Society of Nephrology},
  publisher = {Ovid Technologies (Wolters Kluwer Health)},
  author = {Inker,  Lesley A. and Heerspink,  Hiddo J. L. and Tighiouart,  Hocine and others},
  year = {2019},
  month = jul,
  pages = {1735–1745}
}

@article{inker2023gfr,
  title = {A meta-analysis of {GFR} slope as a surrogate endpoint for kidney failure},
  volume = {29},
  ISSN = {1546-170X},
  url = {http://dx.doi.org/10.1038/s41591-023-02418-0},
  DOI = {10.1038/s41591-023-02418-0},
  number = {7},
  journal = {Nature Medicine},
  publisher = {Springer Science and Business Media LLC},
  author = {Inker,  Lesley A. and Collier,  Willem and Greene,  Tom and others},
  year = {2023},
  month = jun,
  pages = {1867–1876}
}

@article{Schrier2014,
  title = {Blood Pressure in Early Autosomal Dominant Polycystic Kidney Disease},
  volume = {371},
  ISSN = {1533-4406},
  url = {http://dx.doi.org/10.1056/NEJMoa1402685},
  DOI = {10.1056/nejmoa1402685},
  number = {24},
  journal = {New England Journal of Medicine},
  publisher = {Massachusetts Medical Society},
  author = {Schrier,  Robert W. and Abebe,  Kaleab Z. and Perrone,  Ronald D. and others},
  year = {2014},
  month = dec,
  pages = {2255–2266}
}

\end{document}